# Proper Orlicz approach for assessing inland fishery resources with an application to parametric insurance

Hidekazu Yoshioka[1,*]

[1] Graduate School of Advanced Science and Technology, Japan Advanced Institute of Science and Technology, 1-1 Asahidai, Nomi, Ishikawa, Japan

* Corresponding author: yoshih@jaist.ac.jp, ORCID: 0000-0002-5293-3246

## ***Abstract***

Natural resource management faces uncertainties in the environment and in the dynamics of biological populations. For this reason, a framework for providing compensation based on the quantity of a resource, including parametric insurance, is important; however, there are not abundant studies about frameworks being applied to inland fishery resources. This study proposes a mathematical framework for parametric insurance in inland fisheries by focusing on migratory fish, where the index to be modelled is the total fish count each year. The (normalized) daily fish count is described by a stochastic differential equation of the Cox–Ingersoll–Ross bridge type, while the yearly one is described by a discrete-time autoregressive gamma process. Coupling these two layers, we show that the yearly total fish count is heavy-tailed even though each layer is light-tailed, so that extreme years emerge from the interaction between the within-season and interannual dynamics. The index for parametric insurance that we consider is the Haezendonck–Goovaerts type, whose well-posedness turns out to be guaranteed within proper Orlicz spaces, such that the Esscher principle fails. Finally, we apply this framework to *Plecoglossus altivelis altivelis*, a fish species of commercial importance in fisheries that migrates upstream during spring to summer.

## ***Statements & declarations***

**Acknowledgments:** N.A.

**Funding:** This study was supported by the Japan Science and Technology Agency PRESTO No. JPMJPR24KE and the Japan Society for the Promotion of Science KAKENHI No. 25K00240.

**Conflict of Interests:** The author has no relevant financial or nonfinancial interests to disclose.

**Declaration of Generative AI in Scientific Writing:** Claude (Anthropic) was used to assist in drafting parts of the text, and in checking derivations. All mathematical statements and proofs were checked and verified by the author, who takes full responsibility for the final manuscript.

# 1. Introduction

## 1.1 Background

### 1.1.1 Natural resource and parametric insurance

Natural resources, such as fish, crops, and forests, are indispensable for humanity. Their dynamics are often uncertain due to changes in the natural environment, such as climate change, and in the dynamics of biological populations [1-3]. Therefore, natural resource management must face and overcome these uncertainties for a sustainable future.

Parametric insurance, originally developed in agriculture, is a framework that aims to sustainably manage natural resources while accepting their inherent uncertainties [4,5], which is in general an insurance policy that allows for the receipt of compensation from an insurance company when resource yields fall below a specified threshold. The primary reason for parametric insurance is that it allows for the securing of operating capital for the next planting cycle or the resumption of business, following revenue losses or operational shutdowns caused by changes in the natural environment and biological population dynamics. Parametric insurance has also been investigated in coastal management and biodiversity conservation, where the evaluation of environmental and ecological dynamics and implementation of nature-positive solutions play pivotal roles [6-8].

Concerning fisheries as a sector that supplies major food sources, Sethi [9] pointed out that identifying risks, their transfer and portfolio, and financial contracts to manage these risks are essential for the success of increasingly complex fisheries resource management. For marine fisheries, Mumford et al. [10] discussed that insurance can serve to address some forms of uncertainty and would assist both fishery industries in achieving goals such as sustainability, income stability, and productivity. Reimer et al. [11] discussed that a scenario-based approach, on the basis of a philosophy similar to that of parametric insurance, could introduce a responsive regulatory system for marine fisheries management that is tailored to the regional and local context. Watson et al. [12] reviewed the influences of climate shocks, such as marine heatwaves and hurricanes, on marine fisheries and noted that the development of parametric insurance and joint risk pools could facilitate the spread of insurance and enable effective risk transfer, while the lack of data and the difficulty of accurately assessing risks hinder the adoption of insurance.

Thus, parametric insurance in the fisheries sector is still in its early stages of development, leaving room for further theoretical formulation and analysis. Moreover, to the best of the author’s knowledge, there are no existing studies that addressed parametric insurance for inland fisheries, a key subsector of the broader fishing industry. Between 1970 and 2016, populations of migratory freshwater fish declined by an average of approximately 76%; by region, this represents a decrease of approximately 93% in Europe, approximately 84% in Latin America and the Caribbean, and approximately 59% in Asia-Oceania [13]. In Japan, the decline in the number of members of fisheries cooperatives is also a serious issue when considering the management of inland fishery resources [14]. There appears to be scope for considering parametric insurance within inland fisheries, particularly when evaluating economic support measures to address issues related to resource management.

### 1.1.2 Modelling studies

As reviewed below, the theory of parametric insurance has been discussed from the perspective of stochastic models capable of efficiently describing the uncertainties associated with environmental and natural resources. For parametric insurance in agriculture, a static optimization model has been applied to insurance contracts regarding frost damage [15]. A multiperiod stochastic optimization model has been proposed for crop management under climate change [16]. Stochastic differential equations (SDEs) of the Ornstein–Uhlenbeck type have been applied to modelling weather derivatives by focusing on temperature risks [17,18], crop insurance for maize [19], and long-memory settings [20]. Neural network-based approaches have also been applied to weather derivatives [21]. SDE models have been applied to a more complex situation where investment in green technology is accounted for [22]. The net present value approach has been applied to risk transfer in coastal management [23]. A discrete-time multisector model has been investigated by focusing on climate risk premiums for sea level rise or temperatures [24].

In inland fisheries, population dynamics, such as the number of fish migrating upstream, the quantity caught per unit of time, and stocks, could serve as a basis for considering parametric insurance; however, existing studies suggest that these population dynamics are characterized by significant uncertainty. Field studies have revealed that the fish count of migrants is highly uncertain on yearly [25,26], daily [27,28], and (sub)hourly timescales [29,30]. Recently, focusing on *Plecoglossus altivelis altivelis* (Ayu) as a commercially important species in Japan, Yoshioka [31] pointed out that the fluctuating nature of fish count is different between daily and subhourly scales, suggesting the need to model uncertainty in a manner that accounts for the relevant time scale. Thus, to develop parametric insurance in inland fisheries, a proper mathematical framework for the evaluation of uncertainties in the population dynamics of fishery resources is necessary.

### 1.1.3 Formulation of risks

Within the framework of insurance mathematics, the payment of insurance premiums based on some expected value of a given index has been discussed. In particular, with the possibility that the uncertainty inherent in a model might be over- or underestimated in mind, studies have been conducted into robust insurance metrics. Wasserstein distances have been utilized for designing robust insurance contracts as constrained optimization problems [32,33]. Quantile-based metrics have been studied, which focus particularly on extreme events [34,35]. Exponential moment-based approaches (Esscher principle) have also been proposed as insurance metrics [36,37]. Utility-based insurance risk analysis between an insurance company and multiple agents has been discussed [38]. Insurance risk analysis based on a jump process with trend has also been investigated, by exploiting its analytical tractability [39].

A key consideration in designing insurance metrics is whether the metric in question is well-defined. In other words, the design must ensure that when the relevant random variables are applied to the insurance metric, the resulting value remains bounded. This mathematical problem can be discussed rigorously within the framework of Orlicz spaces (Chapter 13 in Rubshtein et al. [40]), which are Banach spaces of random variables having certain tail behaviors. Bellini et al. [41] defined risk measures in finance and insurance within the framework of Orlicz spaces. The approach has also been applied to Haezendonck–Goovaerts risk measures [42] and their dynamic versions [43], Orlicz spaces with heterogeneity [44], and backward SDEs [45].

In application, a proper Orlicz space should be identified for designing parametric insurance of natural resources; however, this point has not been studied well in the literature to the best of the author’s knowledge. This research background motivated the present study explained in the next subsection.

## 1.2 Aim and contribution

The objective of this paper is to propose and analyze a mathematical framework for parametric insurance of natural resource management by focusing on migratory fish as a case study where the target population dynamics are uncertain. This paper has three contributions, as described below.

We consider the population dynamics of migratory fish at both daily and yearly timescales, where the former is modelled through an SDE and the latter by a discrete-time statistical model, leading to a temporally hybrid model. The SDE part for (normalized) daily fish count is based on the Cox–Ingersoll–Ross bridge (CIR bridge) proposed in Yoshioka [31], which is an affine SDE having pinned initial and terminal conditions; this model has been found to be able to capture the stochastic nature, particularly intermittency, of daily fish count. The CIR bridge is an SDE with explosive coefficients, tailored for describing the unit-time count of migratory fish whose unique existence has been established well and is derived from an energy minimization principle having an ecological interpretation [31,46]. The coefficient explosion in the CIR bridge, which is a unique feature of the model, enforces pinning at terminal time.

The discrete-time model for yearly fish count in this study is the autoregressive gamma (ARG) process, which recursively generates nonnegative time series data [47]. The ARG process as well as its variants have been applied to a variety of problems, such as the term structure modelling [48], count dynamics in social media [49], and galactic burst phenomena [50]. Despite the conceptual nature of the ARG process, its analytical tractability is advantageous for the proposed hybrid model. Moreover, the ARG process is derived as an exact discretization of the CIR process [47,51]; the two models therefore possess theoretical consistency, in the sense that both originate from affine processes. Affine processes have been studied in the context of natural resource and environmental management, such as crude oil pricing [52] and natural disaster count [53]; however, their applications to long-term (yearly scale) fisheries management have not been addressed thus far.

We consider parametric insurance metrics based on the yearly fish count, which in our context is given by the product of the time-integral of the CIR bridge and the ARG process. We argue that the insurance metric of the put type is always well-defined, while the collar type is not always so, and the latter needs to be defined along with a proper Orlicz space. Indeed, the exponential moments of the CIR bridge exist only for a sufficiently small exponent, as for classical affine processes [54,55], suggesting that the Esscher principle fails. Based on the tail behavior analysis of the proposed model, we show that the Young function in the latter case is allowed to grow at most $\exp\left(x^{1/2}\right)$ ($x >> 1$), and this provides design guidelines for proper Orlicz spaces. We also investigate Haezendonck–Goovaerts (HG)-type insurance metrics [42] as an extended case, which can also be dealt with based on Orlicz spaces. The HG risk measure is a law-invariant coherent risk measure [56] that naturally generalizes the conditional value-at-risk (CVaR) [57]. Moreover, it can be computed by elementary numerical procedures, namely, a nested bisection method.

Finally, we apply the proposed mathematical framework to the upstream migration of juvenile Ayu in a Class-A river in Japan where fish count data exist for more than 20 years. The count data of migrants have served as an important index for the purpose of predicting good or poor harvests [e.g., 58,59]; the framework presented in this study is, in principle, applicable to other rivers as well, provided that the necessary data (yearly and daily fish count data) are available. Also, to the best of the author’s knowledge, the interannual dynamics of the total fish count at the study site have not been mathematically modelled so far, and this gap is addressed in this study.

The rest of this paper is organized as follows. **Section 2** introduces the CIR bridge and ARG process, and a hybrid model based on them. **Section 3** presents the insurance metrics and investigates their basic properties, including the well-posedness and some auxiliary results. **Section 4** applies the proposed mathematical framework to the upstream migration of Ayu. **Section 5** concludes this study and presents its perspectives. **Appendix** contains proofs and auxiliary results.

# 2. Mathematical model

## 2.1 Preliminaries

Models in this paper are defined on a complete filtered probability space (e.g., Chapter 5 in Karatzas and Shreve [60]). Each year is modelled as an interval $\left[0, \overline{T}\right)$, where $t = 0$ corresponds to the beginning of January 1 and $t = \overline{T}$ to the end of December 31 in the same year. The year is numbered $n = 1, 2, 3, \ldots$, and the start and end of fish migration in year $n$ are denoted by $\tau_n$ and $T_n$, respectively, where we assume $0 < \tau_n < T_n < \overline{T}$. The total fish count of migrants in year $n$ is denoted by $S_n$. Probability is denoted by $\mathbb{P}$, expectation by $\mathbb{E}$, variance by $\mathbb{V}$, and coefficient of variation (CV) by $\mathbb{CV}$.

## 2.2 CIR bridge

### 2.2.1 Basic formulation

We fix the year $n$ throughout this subsection. Our model targets the situation where the populations of migrating fish are counted at a fixed observation point placed along a river. The fish population is evaluated through the unit-time fish count (ind/T), with “T” being the time unit. We assume that the unit-time fish count (in a dimensional form) is sufficiently large so that it can be considered a real variable.

The migration period is given by $\left[\tau_n, T_n\right]$, and the unit-time fish count at time $t$ is denoted by $X_t^{(n)}$. We assume that $X_t^{(n)}$ follows the CIR bridge, which is an Itô’s SDE of the affine type [31]:

$$\mathrm{d}X_t^{(n)} = \left( a_t^{(n)} - \frac{b^{(n)}}{T_n - t} X_t^{(n)} \right) \mathrm{d}t + \sigma_t \sqrt{\frac{b^{(n)}}{T_n - t} X_t^{(n)}} \mathrm{d}B_t^{(n)}, \quad \tau_n < t < T_n \tag{1}$$

subject to the initial condition $X_{\tau_n}^{(n)} = 0$. Here, $B_t^{(n)}$ ($T^{1/2}$) is a one-dimensional standard Brownian motion, $a_t^{(n)} \geq 0$ ($ind/T^2$) is the source that represents the supply of migrants from downstream, $b^{(n)} > 0$ (-) is the reversion, and $\sigma_t^{(n)} \geq 0$ ($ind^{1/2}/T$) is the volatility that modulates fluctuations in the fish count. We assume that all $B_t^{(n)}$ ($T^{1/2}$, $n = 1, 2, 3, \ldots$) are mutually independent. The CIR bridge (1) is a stochastic model whose coefficients have been designed heuristically, but is able to capture realistic daily fish count dynamics; sample paths generated by (1) based on the identified coefficients from real data are intermittent and have burst-and-rest structures, being consistent with the reality [31].

Throughout this paper, we employ the following assumption, under which the CIR bridge (1) admits a unique pathwise (strong) solution that is nonnegative for all $t \in [\tau_n, T_n]$ almost surely such that the terminal value $X_{T_n}^{(n)} = 0$ is satisfied with probability 1, thereby bridging the initial and terminal values. The positivity of $a_t^{(n)}, \sigma_t^{(n)}$ is satisfied in our application.

***Assumption 1***

*The coefficients $a_t^{(n)}$ and $\sigma_t^{(n)}$ are nonnegative and continuous for all $t \in [\tau_n, T_n]$. In addition, $a_t^{(n)}, \sigma_t^{(n)} > 0$ for all $t \in (\tau_n, T_n)$.*

***Remark 1.*** The coefficient $b^{(n)} / (T_n - t)$ in the last term in (1) can be absorbed into $\sigma_t^{(n)}$, but in this case, **Assumption 1** needs to be modified accordingly. The formulation (1) is essential for the biological interpretation of fish migration, where $b^{(n)} / (T_n - t)$ comes from certain biological clocks [46].

### 2.2.2 Total fish count

The total number of migrants in year $n$ is given by the time integral

$$I_n = \int_{\tau_n}^{T_n} X_t^{(n)} \mathrm{d}t. \tag{2}$$

Its expectation $m_n$ is given by

$$m_n = \mathbb{E}\left[ \int_{\tau_n}^{T_n} X_t^{(n)} \mathrm{d}t \right] = \int_{\tau_n}^{T_n} \mathbb{E}\left[ X_t^{(n)} \right] \mathrm{d}t \tag{3}$$

with

$$\mathbb{E}\left[ X_t^{(n)} \right] = \int_{\tau_n}^{t} a_s^{(n)} \exp\left( -\int_s^t \frac{b^{(n)}}{T_n - u} \mathrm{d}u \right) \mathrm{d}s = \int_{\tau_n}^{t} a_s^{(n)} \left( \frac{T_n - t}{T_n - s} \right)^{b^{(n)}} \mathrm{d}s, \tag{4}$$

which is derived by taking the expectation of (1). Throughout this paper, we employ the following assumption.

***Assumption 2***

*There exists a constant $\hat{m} > 0$ such that $m_n = \hat{m}$ for any $n = 1, 2, 3, \ldots$.* *(5)*

This assumption means that the present CIR bridge describes the dynamics of the normalized fish count, which is consistent with the nondimensionalization method employed for model identification in the previous study [31]; see **Section 4** and **Appendix B**.

***Remark 2.*** Instead, one may normalize the ARG process presented in the next subsection. In any case, either the CIR bridge or ARG process needs to be normalized in our framework.

## 2.3 ARG process

We assume that the total fish count $S_n$ in year $n$ is given by $S_n = Y_n I_n$, where $I_n$ is given by (2) and the sequence $\left(Y_n\right)_{n=0,1,2,\ldots}$, which is assumed to be independent of $\left(I_n\right)_{n=0,1,2,\ldots}$, is recursively defined through the following Poisson–gamma mixture: given $Y_0 \geq 0$,

$$Z_{n+1} \middle| Y_n \sim P\left(\frac{\rho Y_n}{c}\right), \quad n = 0, 1, 2, \ldots \tag{6}$$

and

$$Y_{n+1} \middle| Z_{n+1} \sim \gamma\left(\delta + Z_{n+1}, c\right), \quad n = 0, 1, 2, \ldots, \tag{7}$$

which is the state-space representation of the ARG process in Gourieroux and Jasiak [47]. Here, $P(\Lambda)$ represents the Poisson distribution with intensity $\Lambda \geq 0$ ($\mathbb{P}(y = k) = \Lambda^k e^{-\Lambda} / k!$, $k = 0, 1, 2, \ldots$), $\gamma(\alpha', \beta')$ represents the gamma distribution with a probability density of $\beta'^{-\alpha} y^{\alpha'-1} e^{-y/\beta'} / \Gamma(\alpha')$ for $y > 0$ ($\Gamma$ is the gamma function), $\delta > 0$ is the baseline shape parameter, $c > 0$ is the scale parameter, and $\rho \in [0, 1)$ is the interannual persistence parameter. The construction (6)-(7) admits a natural interpretation as a discrete-time branching mechanism with immigration, where the migrants of one year contribute to the next year through $Z_{n+1}$, while $\delta$ represents an external contribution independent of the previous year.

The conditional Laplace transform of the ARG process is explicitly available (Lemma 1 in Gourieroux and Jasiak [47]):

$$\mathbb{E}\left[e^{-uY_{n+1}} \middle| Y_n\right] = (1 + cu)^{-\delta} \exp\left(-\frac{\rho u}{1 + cu} Y_n\right) \text{ for } u \geq 0. \tag{8}$$

One can obtain cumulants in any order from the formula (8). For example, the first two conditional cumulants are explicitly given as follows (Proposition 3 in Gourieroux and Jasiak [47]): for $n = 0, 1, 2, \ldots$,

$$\mathbb{E}\left[Y_{n+1} \middle| Y_n\right] = \delta c + \rho Y_n, \text{ and } \mathbb{V}\left[Y_{n+1} \middle| Y_n\right] = \delta c^2 + 2\rho c Y_n. \tag{9}$$

The transition probability density of the ARG process is given in the closed form ($y'$ is the state at the one-step future year $n+1$ and $y$ is the state at the current year $n$):

$$p\left(y'|y\right)=\sum_{z=0}^{\infty}\frac{e^{-\rho y/c}\left(\rho y/c\right)^{z}}{z!}\frac{y'^{\,\delta+z-1}e^{-y'/c}}{\Gamma\left(\delta+z\right)c^{\delta+z}} \quad \text{for} \quad y,y'>0. \tag{10}$$

***Remark 3.*** The ARG process admits the difference form

$$Y_{n+1}=\delta c+\rho Y_n+\sqrt{\delta c^2+2\rho cY_n}\,\varepsilon_{n+1}, \tag{11}$$

where $\left(\varepsilon_n\right)_{n=1,2,3,\ldots}$ is a sequence of martingale differences with unit conditional variance, which is neither Gaussian nor identically distributed, since its law depends on $Y_n$ [51]. The difference equation (11) is interpreted as an exact discretization of a CIR process (Proposition 8 in Gourieroux and Jasiak [47]), but this correspondence is not utilized in this paper.

We conclude this subsection with key properties of the total fish count $S_n=Y_nI_n$ (for the proof, see **Appendix A**). First, the CV of $S_n$ is given by

$$\mathbb{CV}\left[S_n\right]=\sqrt{\left(\left(\mathbb{CV}\left[I_n\right]\right)^2+1\right)\left(\left(\mathbb{CV}\left[Y_n\right]\right)^2+1\right)-1}. \tag{12}$$

Second, the autocorrelation $\text{ACF}\left(j\right)$ of $\left(S_n\right)_{n=0,1,2,\ldots}$ at lag $j=1,2,3,\ldots$ is given by

$$\text{ACF}\left(j\right)=\frac{\left(\mathbb{CV}\left[Y_n\right]\right)^2}{\left(\mathbb{CV}\left[S_n\right]\right)^2}\rho^j. \tag{13}$$

Also, $\text{ACF}\left(0\right)=1$. The relationships (12) and (13) are utilized in **Section 4**.

## 3. Insurance metrics

We formulate several insurance metrics based on the proposed hybrid model. We then address the well-posedness issue of these insurance metrics. We denote by $\mathfrak{P}\left(S_n\right)$ the payment received by the holder (the fishery cooperative) from the writer (the counterparty) in year $n$, where negative values of $\mathfrak{P}$ indicate payments made by the holder.

### 3.1 Payoff

Let $\mathfrak{P}:\left[0,+\infty\right)\to\mathbb{R}$ be a payoff function that satisfies the following assumption, which is supposed to hold true in the rest of this paper.

***Assumption 3***

*There exist constants $C_0,C_1\ge 0$ and $\beta\in\{0,1\}$ such that*

$$\left|\mathfrak{P}\left(S\right)\right|\le C_0+C_1S^{\beta},\quad S\ge 0. \tag{14}$$

For example, one may consider the put-type contract ($\beta = 0$):

$$\mathfrak{P}(S) = (K - S)_+ \tag{15}$$

with $K > 0$ being a fixed strike and $(x)_+ = \max\{0, x\}$ for any $x \in \mathbb{R}$. A more complex version of (15) has also been studied in Giné et al. [61] and Okhrin et al. [62]. In the context of inland fisheries, the payoff (15) means a contract in which an inland fishery cooperative receives the payoff if the total number of migrants is smaller than the strike, so that it can be used to provide compensation for poor fishing results.

Another example is the call-type contract ($\beta = 1$) (e.g., simplification of that in Collier et al. [63]):

$$\mathfrak{P}(S) = (S - K)_+ . \tag{16}$$

However, interpretation of the call-type payoff does not seem to be easy in inland fisheries because it says that the inland fishery cooperative receives it if the fishing results are rich. Instead, we consider the following collar-type payoff ($\beta = 1$), in which the fishery cooperative finances downside protection by agreeing to pay part of its gains in years of abundant migration runs:

$$\mathfrak{P}(S) = (K_1 - S)_+ - (S - K_2)_+ \tag{17}$$

with strikes $K_1, K_2$ such that $0 < K_1 < K_2 < +\infty$, where the inland fishery cooperative receives the payoff if the fishing result is poor ($S < K_1$), while it must pay the money if the fishing result is rich ($S > K_2$). This “collar-type” contract involves keeping upfront insurance premiums low, or even zero, in exchange for surrendering a portion of the profits earned during years with a rich catch. For fishery cooperatives with limited capital to secure protection, this approach seems to be logical. The key question, however, is how large the payments from the cooperative might become in high-yield years.

One of our main results in the next subsection about the loss, which is defined by $L(S) = -\mathfrak{P}(S)$, implies that exponential-type evaluations (e.g., Esscher principle) of the cooperative’s obligation diverge, and this situation is therefore not realistic, whereas Orlicz premia with suitable Young functions remain finite.

## 3.2 Formulation of risk measure

First, we define Young functions.

***Definition 1***

*A function* $\Phi : [0, +\infty) \to [0, +\infty)$ *is called a Young function if it is convex, strictly increasing,* $\Phi(0) = 0$*,* $\Phi(1) = 1$*, and* $\Phi(x) \to +\infty$ *under* $x \to +\infty$.

The condition $\Phi(1) = 1$ is to normalize $\Phi$. Second, we define Orlicz premia.

***Definition 2***

*Given a Young function $\Phi$ and a constant $\alpha \in (0,1)$, the Orlicz premium for a nonnegative random variable $L$ is defined as*

$$\pi_{\Phi,\alpha}(L) = \inf\left\{h > 0 : \mathbb{E}\left[\Phi\left(\frac{L}{h}\right)\right] \le 1-\alpha\right\}. \tag{18}$$

*Its right-hand side is replaced by $+\infty$ if the set inside “{}” is null.*

Third, we define HG risk measures.

***Definition 3***

*Given a Young function $\Phi$ and a constant $\alpha \in (0,1)$, the HG risk measure for a real random variable $L$ is set as follows:*

$$H_{\Phi,\alpha}(L) = \inf_{x \in \mathbb{R}}\left\{x + \pi_{\Phi,\alpha}\left((L-x)_+\right)\right\}. \tag{19}$$

Finally, we define Orlicz spaces, which play a key role in studying $H_{\Phi,\alpha}$.

***Definition 4***

*Given a Young function $\Phi$, the Orlicz space is the following space of real random variables:*

$$\mathbb{L}^{\Phi} = \left\{L : \mathbb{E}\left[\Phi\left(\frac{|L|}{h}\right)\right] < +\infty \text{ with some } h > 0\right\}. \tag{20}$$

*We equip the space $\mathbb{L}^{\Phi}$ with the Luxemburg norm*

$$\|L\|_{\Phi} = \inf\left\{h > 0 : \mathbb{E}\left[\Phi\left(\frac{|L|}{h}\right)\right] \le 1\right\}. \tag{21}$$

The space $\mathbb{L}^{\Phi}$ is a Banach space (e.g., Gao et al. [64]). If we define $\Phi_{\alpha} = \Phi / (1-\alpha)$ for $\alpha \in (0,1)$, then, by **Definition 2**, $\pi_{\Phi,\alpha}(L) = \|L\|_{\Phi_{\alpha}}$ for any nonnegative random variables $L$. Additionally, by **Definition 3**, $L_+ \in \mathbb{L}^{\Phi}$ if and only if $H_{\Phi,\alpha}(L) < +\infty$.

HG risk measures are law-invariant coherent risk measures on $\mathbb{L}^{\Phi}$ (Proposition 3(e) in Bellini and Rosazza Gianin [42]) and include the CVaR as a special case. Their well-posedness is guaranteed even under conditions where the Esscher principle fails, as shown in the next subsection, and moreover, it can be computationally implemented through an elementary numerical algorithm as carried out in this paper. The parameter $\alpha$ represents the (generalized) quantile level, or confidence level, to evaluate tail risks. In contrast, the Young function $\Phi$ nonlinearly controls the tail heaviness and hence finiteness of the HG risk measures.

The implications of each quantity in the HG risk measure (19) are as follows. The minimizing $x = x^* \in \mathbb{R}$ in (19) is called the Orlicz quantile; in the simplest case $\Phi(x) = x$, $x^*$ is the value-at-risk and can be interpreted as the self-retention level. The other term under the optimality, which is $\pi_{\Phi,\alpha}\left(\left(L - x^*\right)_+\right)$, is the amount by which the excess beyond that threshold is valued, adjusted using the Orlicz premium. From the perspective of a fisheries cooperative, particularly for the collar-type case, the cooperative’s loss $L$ is negative (representing a receipt) during years of poor catch and positive (representing a payment) during years of abundant catch. In this context, $x^*$ can be interpreted as the level of payment in a year with an abundant catch, which is anticipated and for which funds are set aside internally. The HG risk measure then adds an additional amount to account for even more extreme, highly abundant catch years. Theoretically, $x^*$ can be negative; in this case, the threshold is drawn at a level at which the cooperative still receives $\left|x^*\right|$, and every deviation above this level, from reduced receipts in moderately poor years to payments in years of abundant runs, is charged through the Orlicz premium. Thus, $x^*$ should be interpreted as an auxiliary threshold that balances the two terms in the definition (19), whereas the quantity relevant to the cooperative is $H_{\Phi,\alpha}(L)$, the amount to be set aside for its payments.

***Remark 4.*** According to Proposition 12 in Bellini and Rosazza Gianin [56] (see also Gao et al. [64] to deal with unbounded random variables), for bounded random variables, $H_{\Phi,\alpha}$ is monotonically increasing ($H_{\Phi,\alpha}(L_1) \le H_{\Phi,\alpha}(L_2)$ if $L_1 \le L_2$), translation invariant ($H_{\Phi,\alpha}(L + c) = H_{\Phi,\alpha}(L) + c$ for any $c \in \mathbb{R}$), positively homogeneous ($H_{\Phi,\alpha}(cL) = cH_{\Phi,\alpha}(L)$ for any $c > 0$), and subadditive ($H_{\Phi,\alpha}(L_1 + L_2) \le H_{\Phi,\alpha}(L_1) + H_{\Phi,\alpha}(L_2)$). Additionally, Example 18 in Bellini and Rosazza Gianin [56] shows that $H_{\Phi,\alpha}$ is identical to the expected shortfall when $\Phi(x) = x$.

## 3.3 Well-posedness

We present our main theoretical results in this paper. Before stating them, we present a lemma about Laplace transforms of $I_n$, motivating the use of proper Orlicz spaces that do not rely on the Esscher principle. The core of the proof uses Sturm’s theorem (Theorem 9.39 in Teschl [65]). We fix the year $n$ in this subsection.

***Lemma 1***

*There exists a constant $\lambda^* > 0$ such that*

$$\mathbb{E}\left[\exp\left(\lambda I_n\right)\right] = \begin{cases} +\infty & \left(\lambda > \lambda^*\right) \\ < +\infty & \left(\lambda < \lambda^*\right) \end{cases}. \tag{22}$$

***Remark 5.*** Yoshioka [66] studied a similar problem to find some $\lambda > 0$ (in our context) such that the exponential moment (22) exists but did not prove the existence of an upper bound of $\lambda$, while **Lemma 1** sharpens this result in two steps; the exponential moment is finite for all $\lambda < \lambda^*$, where $\lambda^*$ is characterized through a singular Sturm–Liouville problem, and it is infinite for all $\lambda > \lambda^*$. The latter property, which was not addressed previously, is essential for **Proposition 1**.

Our first main theoretical result states that the Esscher principle, which corresponds to exponential-type $\Phi$, fails in our model.

***Proposition 1***

$$\mathbb{E}\left[\exp\left(\lambda S_n\right)\right] = +\infty \text{ \textit{for any} } \lambda > 0. \tag{23}$$

This implies that exponential Young functions may not be allowed when the collar-type loss is considered. Moreover, the random variable $S_n$ is heavy-tailed according to Definition 2.4 in Foss et al. [67].

Our second main result states that the HG risk measure is well-defined if Young functions grow at most $\exp\left(x^{1/2}\right)$ ($x >> 1$). For this purpose, we set the following Young function:

$$\Phi^{(1/2)}(x) = \frac{e^{\sqrt{1+x}} - e}{e^{\sqrt{2}} - e}, \quad x \geq 0. \tag{24}$$

***Proposition 2***

*Assume that $\left(Y_n\right)_{n=0,1,2,\ldots}$ is stationary. Then, there exists a sufficiently large $h = h_0 > 0$ such that*

$$\mathbb{E}\left[\Phi^{(1/2)}\left(\frac{S_n}{h_0}\right)\right] < +\infty. \tag{25}$$

*Therefore, $H_{\Phi^{(1/2)},\alpha}\left(L\left(S_n\right)\right) < +\infty$ for the collar-type loss.*

***Remark 6.*** By inspecting **Proof of Proposition 2**, the exponential tail in the transition probability density (10) shows that a statement similar to (25) holds true for the conditional version, which are computationally examined in **Section 4**.

HG risk measures are well-defined for the other Young functions such as $\Phi(x) = x^p$ ($p \geq 1$). **Figure 1** compares several Young functions used later, showing that $\Phi(x) = \Phi^{(1/2)}(x)$ is smaller than $\Phi(x) = x$ for small $x$ values, i.e., $x^5 < x^2 < \Phi^{(1/2)}(x) < x$ for $0 < x < 1$. For $1 < x \lesssim 80$, we have $x < \Phi^{(1/2)}(x) < x^2 < x^5$, which is the range relevant to the computed HG risk measures in **Section 4**; for sufficiently large $x$, $\Phi^{(1/2)}$ eventually exceeds $x^p$.

Note that $\Phi^{(1/2)}$, as well as any Young function of exponential type, does not satisfy the so-called $\Delta_2$ condition [64], whereas the power-type ones $\Phi(x) = x^p$ do. Without the $\Delta_2$ condition, HG risk measures are not necessarily continuous with respect to dominated almost-sure convergence, although they always satisfy the Fatou property [64]. Our numerical results with $\Phi^{(1/2)}$ should therefore be understood as approximations based on sample distributions, whose reliability is examined in **Appendix C**.

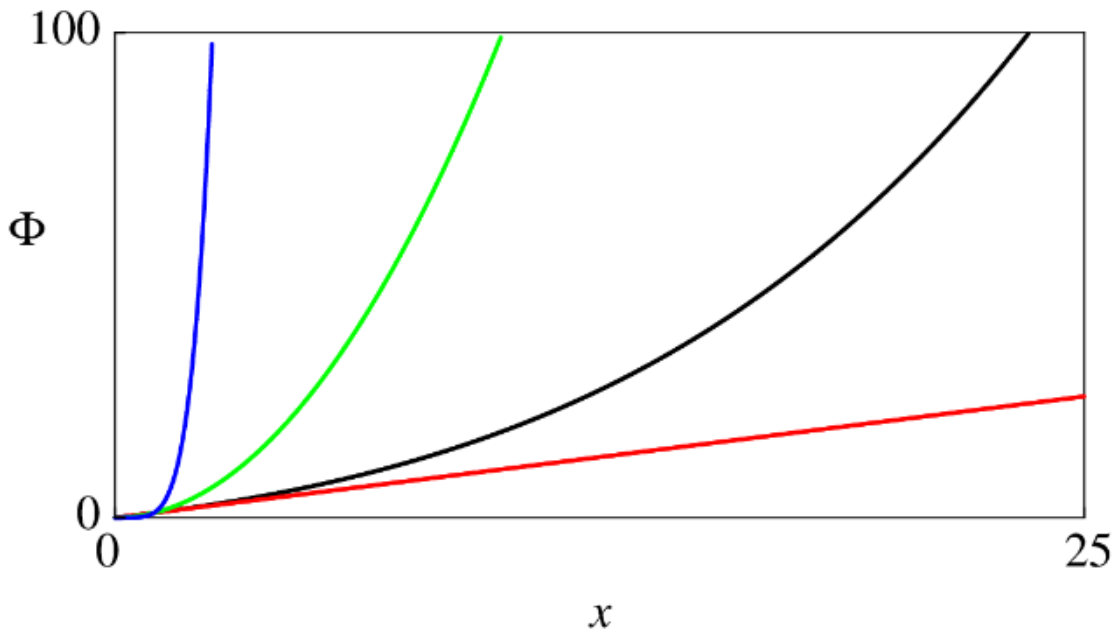

**Figure 1.** Young functions $\Phi$ used in this paper. Color legends represent $\Phi^{(1/2)}$ (black) and the power types (red: $p = 1$, green: $p = 2$, and blue: $p = 5$).

### 3.4 Computation

The HG risk measure $H_{\Phi,\alpha}(L)$ can be computed as follows if the random variable $L$ has a density $p_L$. If $\Phi(x) = x^p$, then

$$\pi_{\Phi,\alpha}(L) = \inf\left\{ h > 0 : \mathbb{E}\left[\left(\frac{L}{h}\right)^p\right] \le 1-\alpha \right\} = \left( \mathbb{E}\left[\frac{1}{1-\alpha} L^p\right] \right)^{\frac{1}{p}}, \tag{26}$$

and hence

$$H_{\Phi,\alpha}(L) = \inf_{x \in \mathbb{R}} \left\{ x + \left( \mathbb{E}\left[\frac{1}{1-\alpha}(L-x)_+^p\right] \right)^{\frac{1}{p}} \right\}. \tag{27}$$

If $p = 1$, then the HG risk measure reduces to CVaR, and the minimizing $x = x^*$ in (27) is the quantile given through the implicit equation

$$\int_{-\infty}^{x^*} p_L(L)\,\mathrm{d}L = \alpha, \tag{28}$$

which may be an interval. For a general $\Phi$, the equation to find $h_x = \pi_{\Phi,\alpha}\left((L-x)_+\right)$ is given by

$$0 = 1 - \alpha - \mathbb{E}\left[\Phi\left(\frac{(L-x)_+}{h_x}\right)\right]. \tag{29}$$

By Proposition 3(a)–(b) of Bellini and Rosazza Gianin [42], the function $x \mapsto x + \pi_{\Phi,\alpha}\left((L-x)_+\right)$ is finite and convex on $\mathbb{R}$ and attains its minimum for any $L \in \mathbb{L}^{\Phi}$ and $\alpha \in (0,1)$. Hence, a minimizer is characterized by the first-order condition

$$0 = -1 - \frac{\mathrm{d}h_x}{\mathrm{d}x}, \tag{30}$$

which is written without using $\frac{\mathrm{d}h_x}{\mathrm{d}x}$ as (for the proof, see **Appendix A**)

$$0 = -1 + \mathbb{E}\left[\mathbb{I}(L > x)\Phi'\left(\frac{(L-x)_+}{h_x}\right)\right] \Big/ \mathbb{E}\left[\frac{(L-x)_+}{h_x}\Phi'\left(\frac{(L-x)_+}{h_x}\right)\right]. \tag{31}$$

The system (29)-(31) is computed through a nested bisection method (bisection method for $x$ where each $h_x$ is computed through another bisection method), where expectations are evaluated with 4,000,000 independent pairs of $S_n = Y_n I_n$ (see **Appendix C**).

# 4. Application

## 4.1 Target data and model

We focus on Ayu, which is a commercially important inland fishery resource in Japan and constitutes approximately 10% of the total inland fish catch in the country [68]. This fish species has a one-year life cycle characterized by migration between the ocean and rivers (for details about their life history, see Tsukamoto and Uchida [69]). We focus on the upstream migration of juvenile Ayu from sea to river during spring to summer (late February to June), where the total fish count each day or each year has been considered an index that characterizes good or poor yields [e.g., 58,59].

The study site in this paper is the Nagara River Estuary Barrage (35°4′48″N, 136°41′51″E) near the mouth of the Nagara River, Japan, where the daily fish count of the upstream migrants of Ayu have been monitored by the Japan Water Agency based on a video recording system installed within a section of its fishway during 2003–2025 (**Table D1 in Appendix**). Since this kind of observational data (manual counting based on video images until 2022 and AI-based counting since 2023) is not available for every river in Japan, the data for the Nagara River are valuable in that sense. The migration season covers approximately four months, the observation period of each year ranges from 111 to 143 days, and no stocking is conducted at the site. Three inland fishery cooperatives, which are the Nagaragawa fishery cooperative (downstream, Ayu fishing opens on May 11)[1], Nagaragawatyuou fishery cooperative (midstream, Ayu fishing opens on

[1] Nagaragawa fishery cooperative. http://www.nagara.or.jp/01_info/i01-1.html Last accessed on November 24, 2026.

June 1)[2], and Gujo fishery cooperative (upstream, Ayu fishing opens around June 1)[3], authorize the fishing of Ayu in the mainstream Nagara River.

According to **Table D1 in Appendix**, the annual total counts $S_n$ have a mean of approximately $8.4 \times 10^5$ and a median of approximately $7.9 \times 10^5$, with a CV of 0.730. The minimum of approximately $7.0 \times 10^4$ was recorded in 2005, and the maximum of approximately $2.7 \times 10^6$ was recorded in 2008, a ratio of nearly 40. This large variability, including extreme years, is consistent with the heavy-tailed nature implied by **Propositions 1 and 2**, involving extreme rare events in the time series [70,71]. Additionally, low-run years were concentrated in 2003 to 2006 and high-run years in 2008 and 2009, suggesting some interannual persistence; the lag-one correlation is 0.43 (Pearson, p value 0.048) and 0.38 (Spearman, p value 0.085). No significant monotone trend was detected (Kendall’s $\tau = 0.24$, exact p value 0.11). The annual total counts $S_n$ are nearly uncorrelated with the number of observation days (Pearson 0.07, p value 0.76; Spearman $-0.20$, p value 0.37), which supports modelling the daily and annual profiles separately as in the proposed hybrid model.

Finally, the present dataset covers 23 consecutive years of the video-recorded daily counts at a single fixed site (with manual counting until 2022 and AI-based counting since 2023), which is a relatively long record for upstream migration data of fish in inland waters. Video records allow the counts to be re-examined and verified, which is a desirable property for an index underlying parametric insurance, as the index should be objective and verifiable by both parties.

## 4.2 Model identification

The daily fish count $X_t^{(n)}$ is described by the CIR bridge identified in Yoshioka [31] (**Section B in Appendix**), from which we model $I_n$ through the relationship (2), and the annual scale is modelled by the ARG process introduced in **Section 2.3**. Here, we assume that the unit-time fish count is normalized so that **Assumption 2** is satisfied with $\hat{m} = 1$.

Before identifying the ARG process, we need to ensure that $\mathbb{CV}[I_n]$ of $I_n$ is smaller than that $\mathbb{CV}[S_n]$ of $S_n = Y_n I_n$; by assuming that $I_n$ and $Y_n$ are independent, (12) shows that we must have $\mathbb{CV}[I_n] < \mathbb{CV}[S_n]$. Simulating 4,000,000 sample paths for the CIR bridge of **Section B in Appendix** yields $\mathbb{CV}[I_n] = 0.244$, showing that $\mathbb{CV}[I_n] < \mathbb{CV}[S_n]$ is satisfied. As a byproduct of (12), we obtain

$$\mathbb{CV}[Y_n] = \sqrt{\frac{\left(\mathbb{CV}[S_n]\right)^2 + 1}{\left(\mathbb{CV}[I_n]\right)^2 + 1} - 1} = 0.668. \tag{32}$$

[2] Nagaragawatyuou fishery cooperative. http://www.nagaragawachuoh.or.jp/ryouyuu_annai/ryouyuu_annai_01.htm Last accessed on November 24, 2026.

[3] Gujo fishery cooperative. https://www.gujo-fc.or.jp/news/20260601/ Last accessed on November 24, 2026.

This implies that the variation in $S_n$ is mainly explained by $Y_n$, while the contribution of $I_n$ is not negligible. Here, $\mathbb{CV}[I_n]$ quantifies the within-season stochasticity implied by the daily dynamics of the identified CIR bridge. Note that **Propositions 1 and 2** hold true as long as $I_n$ is non-degenerate, irrespective of the value of $\mathbb{CV}[I_n]$.

We identify the three parameters $\rho, c, \delta$ by using a moment matching method based on $\mathbb{E}[Y_n]$, $\mathbb{CV}[Y_n]$, and $\text{ACF}(1)$, as shown below. Because the ARG process has the gamma distribution $\gamma\left(\delta, \frac{c}{1-\rho}\right)$ as a stationary density and now $\hat{m} = 1$, we have

$$\mathbb{E}[S_n] = \mathbb{E}[Y_n] = \frac{\delta c}{1-\rho} \quad \text{and} \quad \mathbb{CV}[Y_n] = \frac{1}{\sqrt{\delta}} \tag{33}$$

for average and CV, respectively, and

$$\text{ACF}(1) = \frac{\left(\mathbb{CV}[Y_n]\right)^2}{\left(\mathbb{CV}[S_n]\right)^2} \rho \tag{34}$$

for autocorrelation. Solving these equations yields

$$\delta = \frac{1}{\left(\mathbb{CV}[Y_n]\right)^2}, \quad \rho = \delta \left(\mathbb{CV}[S_n]\right)^2 \text{ACF}(1), \text{ and } c = \mathbb{E}[S_n] \frac{1-\rho}{\delta}. \tag{35}$$

The identification results of the parameter values of $\rho, c, \delta$ are summarized in **Table 1**, with which all the parameter values in the proposed model are identified. Here, we estimated $\text{ACF}(1)$ in Pearson’s sense.

Note that the present identification method, particularly the part (34) using the lag-1 autocorrelation, provides a negatively biased estimate of $\rho$ as for first-order linear autoregressive processes (e.g., Anne et al. [51]), i.e., there may be an underestimation of $\rho$. We therefore conduct a sensitivity analysis for $\rho$.

**Table 1.** Identified values of $\rho, c, \delta$.

| Parameter | Value |
| --- | --- |
| $\delta$ (-) | 2.24 |
| $\rho$ (-) | 0.508 |
| $c$ (ind) | $1.84 \times 10^5$ |

## 4.3 Results and discussion

Since the collar-type losses incurred by the insurance company are bounded above, resulting in a finite evaluation for any Young functions, the following discussion focuses on the fisheries cooperative, which faces potentially unbounded losses. Unless otherwise specified, we compute the HG risk measures for $\alpha = 0.01l$ ($l = 1, 2, ..., 99$) by using the methodology explained at the bottom of **Section 3.4**. We employ the collar-type loss function (17). The values of $K_1$ and $K_2$ are set as $K_1 = 10^5$ and $K_2 = 10^6$, which bound the average $\mathbb{E}[S_n]$. We conduct a sensitivity analysis of $\rho$ in the ARG process and $(K_1, K_2)$ in the payoff.

Here, the loss is measured through the unit of (ind), while its monetary conversion can also be possible by multiplying the loss by a suitable constant having the unit like (yen/ind), e.g., 30 to 70 (yen/ind) [72]. It may also be appropriate to apply an adjustment by multiplying by an additional dimensionless coefficient. In any case, the results presented below do not qualitatively depend on the (non)dimensionalization used because such a dimensionality can be absorbed into $h$ in the Orlicz premium and the HG risk measure $H$ is positively homogeneous (**Remark 4**).

### 4.3.1 Parameter dependence

**Figure 2** shows the computed HG risk measures for different values of $\alpha$, where we assume the Young function $\Phi = \Phi^{(1/2)}$. Also plotted in this figure are the results corresponding to the power-type Young functions $\Phi(x) = x^p$ ($p = 1, 2, 5$). Here, the case $p = 1$ is approximately handled by $p = 1.0001$ as a regularization scheme (**Appendix C**). **Figure 3** shows the corresponding results for the Orlicz quantile $x^*$. As shown in **Figure 2**, the HG risk measure is increasing in $p > 1$, and that with the power case with $p = 1$ gives the smallest, i.e., most optimistic, value, followed by the case with $\Phi^{(1/2)}$. This is explained through the ordering relationship visualized in **Figure 1**, corresponding to the ordering property of the Young functions for $x > 1$. The HG risk measure is increasing in $\alpha$ and blows up as $\alpha$ approaches 1. For a given loss function, $\Phi^{(1/2)}$ is theoretically applicable to heavy-tailed cases, and for practical purposes, the resulting evaluation is moderate. In contrast, power-type Young functions yield larger HG risk measures as $p$ increases. This is because they strongly penalize moderate-sized losses, which is a characteristic distinct from how one might tailor a Young function to account for heavy tails.

**Figure 3** shows that $x^*$ can fall below $-K_1$, the lower bound of the loss, for $p = 2, 5$ and small $\alpha$. Hence, the internality property ($x^* \geq -K_1$) is violated, and $x^*$ is not to be interpreted as a generalized quantile, as pointed out in Example 12 and Section 4 of Bellini and Rosazza Gianin [42]. Also, the value of $x^*$ becomes negative for small $\alpha$, close to 0 for moderate $\alpha$, and positive for large $\alpha$, except for the power case with $p = 5$. This transition behavior, i.e., the sign change of $x^*$, reflects the shape of the loss distribution around 0. The same trend continues to $\alpha$ closer to 1 as well (**Table 2**), demonstrating the robustness of the Young function $\Phi^{(1/2)}$, such that the estimate provided by $\Phi^{(1/2)}$ remains close to the expected shortfall ($p = 1$), with a difference of only about 1–2%, whereas the power-law-based estimates ($p = 2, 5$) diverge significantly.

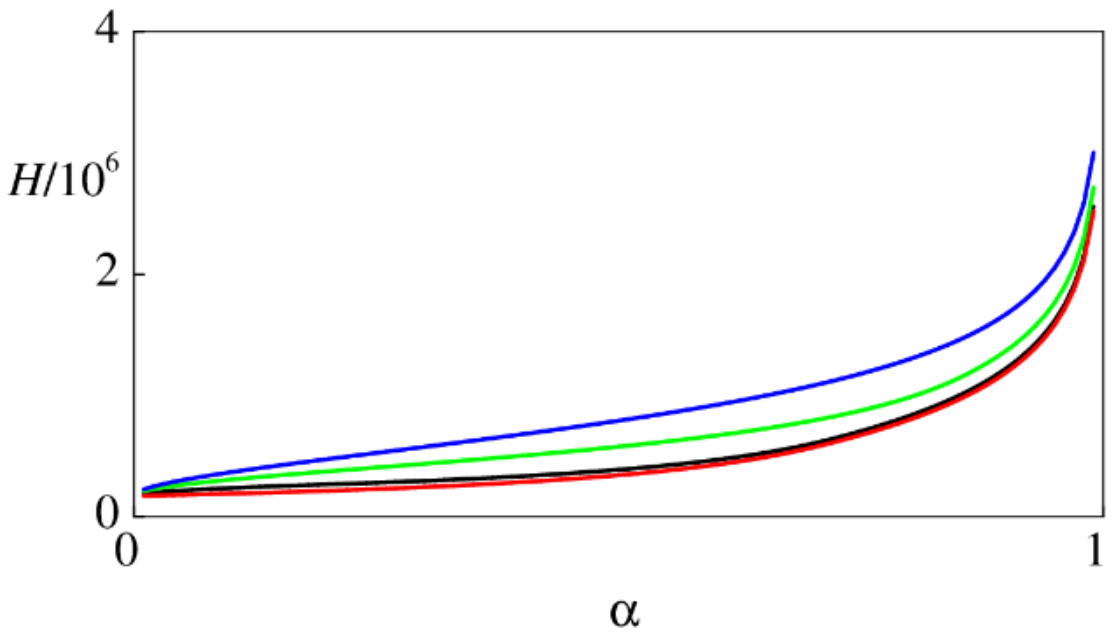

**Figure 2.** Computed HG risk measures $H = H_{\Phi,\alpha}$ as functions of $\alpha$. Color legends represent $\Phi^{(1/2)}$ (black) and the power types (red: $p = 1$, green: $p = 2$, and blue: $p = 5$).

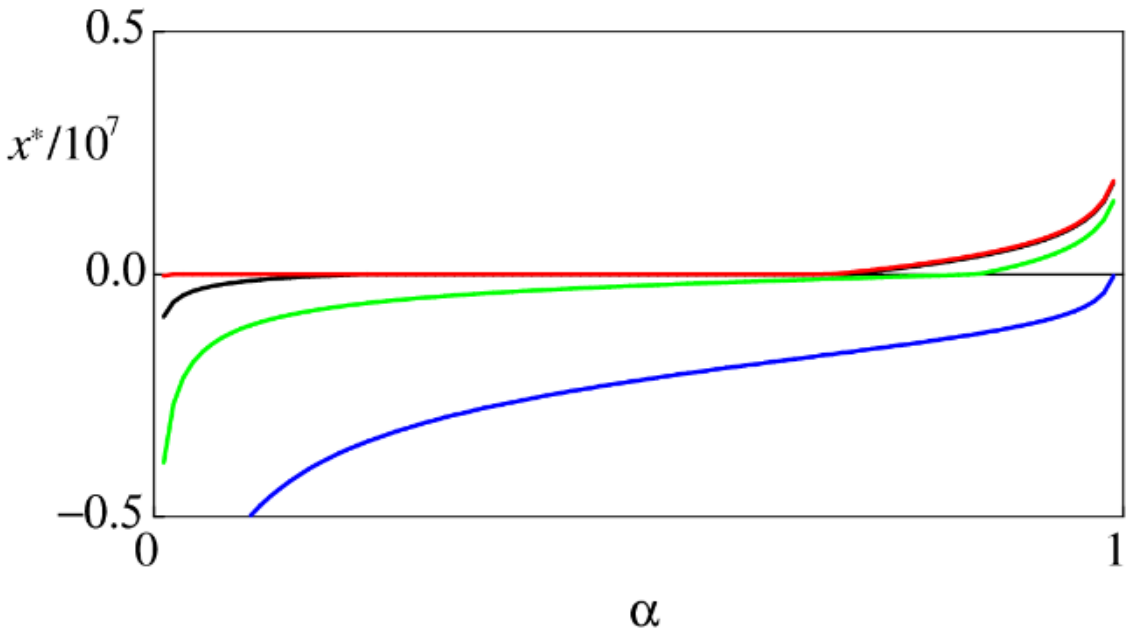

**Figure 3.** Computed Orlicz quantiles $x^*$ as functions of $\alpha$. Color legends represent $\Phi^{(1/2)}$ (black) and the power types (red: $p = 1$, green: $p = 2$, and blue: $p = 5$).

**Table 2.** HG risk measures for $\alpha$ close to 1.

| $H_{\Phi,\alpha}$ | $\Phi(x) = \Phi^{(1/2)}(x)$ | $\Phi(x) = x$ | $\Phi(x) = x^2$ | $\Phi(x) = x^5$ |
| --- | --- | --- | --- | --- |
| 0.991 | 2,618,730 | 2,583,580 | 2,777,390 | 3,066,680 |
| 0.995 | 2,974,550 | 2,939,230 | 3,135,010 | 3,427,800 |
| 0.999 | 3,978,780 | 3,942,390 | 4,143,570 | 4,443,870 |

### 4.3.2 Sensitivity analysis

**Figure 4** shows the computed HG risk measures $H$ for different pairs of $(K_1, K_2)$ with the other parameter values being fixed. Here, we analyze the two cases where $K_1 \to 2K_1$ or $K_2 \to 2K_2$, or both, is assumed. In these cases, the dependence on $K_1$ seems to be almost negligible, and increasing the strike $K_2$ results in a lower $H$, which is due to the present loss function (the negative of (17)), because in this case, there is a smaller monetary risk for the cooperative.

Finally, we investigate the sensitivity of the HG risk measures on the parameter $\rho$ in the ARG process. Assuming stationarity of the ARG process, its stationary distribution does not change by simply modulating $\rho$ because of the third equation in (35). We use a conditional version of the proposed HG risk measure, where the expectation $\mathbb{E}[\bullet]$ is replaced by $\mathbb{E}\left[\bullet \middle| Y_{n-1}\right]$, so that the sequential effect induced by $\rho$ can be evaluated. Note that the conditioning is on the latent annual scale $Y_{n-1}$ rather than on the observed total fish count $S_{n-1}$ (using the latter may need some additional filtering approach). The results presented should thus be interpreted as scenarios in which the scale of the previous year takes the specified value.

**Figure 5** shows the computed HG risk measures with $\Phi = \Phi^{(1/2)}$ for different values of $\rho$ with the third equation in (35) being fixed, so that the stationary distribution does not change, where we examine both the nominal $\rho$ case and a larger one $\rho \to 1.2\rho$ because the former is possibly negatively biased (e.g., Anne et al. [51]). The results obtained suggest that a good catch is more likely followed by another good catch (likewise, a poor catch is followed by another poor catch) for larger $\rho$ values, suggesting the importance of accurately estimating $\rho$ when evaluating risks across multiple years. How much a fisheries cooperative’s reserves for the current year shift depends on whether the previous year saw a bountiful or a poor catch; the greater the persistence in the yearly population dynamics, the wider this gap becomes.

**Figure 6** shows the relative difference between the two $\rho$ values, demonstrating that the influences of $\rho$ are more critical when the total fish count in the previous year is small, which becomes at most 30%, and on average the difference is larger for larger current values for the cases examined here. Additionally, the dependence of the relative difference on $\alpha$ is not monotone, and it seems difficult to analytically evaluate this behavior, suggesting that computational approaches are essential for the proposed mathematical framework, particularly when studying the two-year, conditional version.

The studied river is managed by three fishery cooperatives as explained earlier, and hence the payoff to be received or loss to be paid can be divided by them. Payment weights would depend on the size of the fisheries cooperatives. If, for example, the size of a fishery cooperative is determined through its annual mandatory release amount of farmed Ayu into the mainstream Nagara River in 2026 (i.e., we assume that fisheries cooperatives with higher stocking numbers receive or pay a larger proportion), then 5,042 (kg) for Nagaragawatyuou[4] and 17,000 (kg) for Gujo[5], and undisclosed for Nagara (to the best of the author’s knowledge); nevertheless, it is possible that the various fisheries cooperatives are aware of each other’s financial aspects. It would also be possible to allocate payments according to the scale of the budget of each cooperative. The present framework does not address these issues; however, it can be incorporated into an integrated model to optimize operations of fishery cooperatives.

[4] Nagaragawatyuou fishery cooperative. http://www.nagaragawachuoh.or.jp/ryouyuu_annai/ryouyuu_annai_03.htm Last accessed on December 4, 2026.

[5] Gojo Fishery cooperative https://www.gujo-fc.or.jp/houryu/20260330/ Last accessed on December 4, 2026.

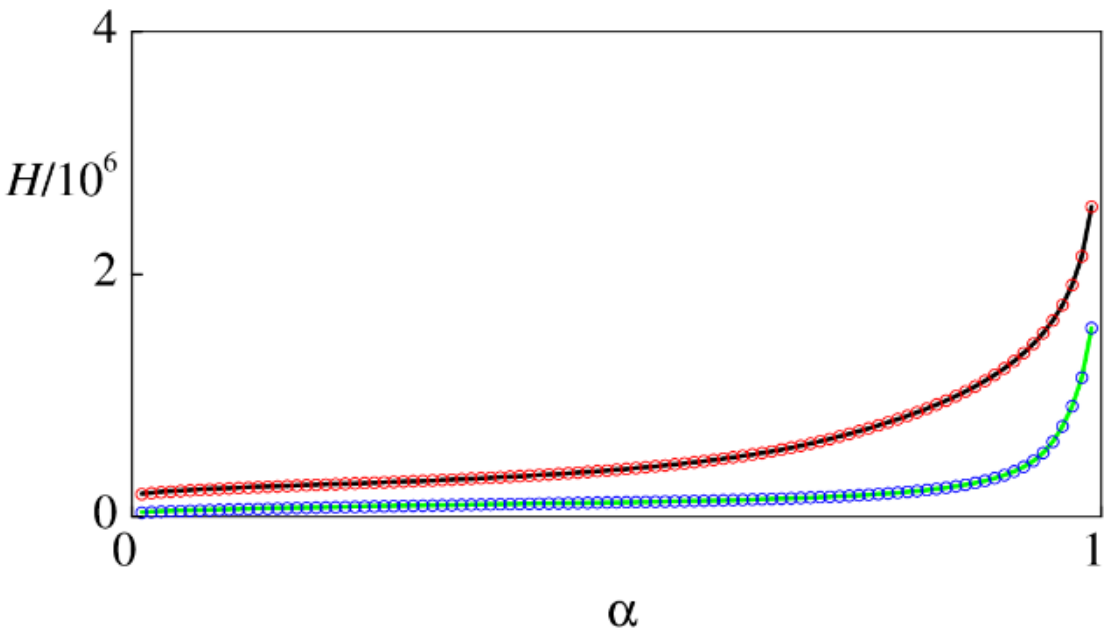

**Figure 4.** Computed HG risk measures $H = H_{\Phi,\alpha}$ as functions of $\alpha$. Legends represent the nominal case (black line) and $K_1 \to 2K_1$ (red circles), $K_2 \to 2K_2$ (green line), and $K_1 \to 2K_1$ with $K_2 \to 2K_2$ (blue circles).

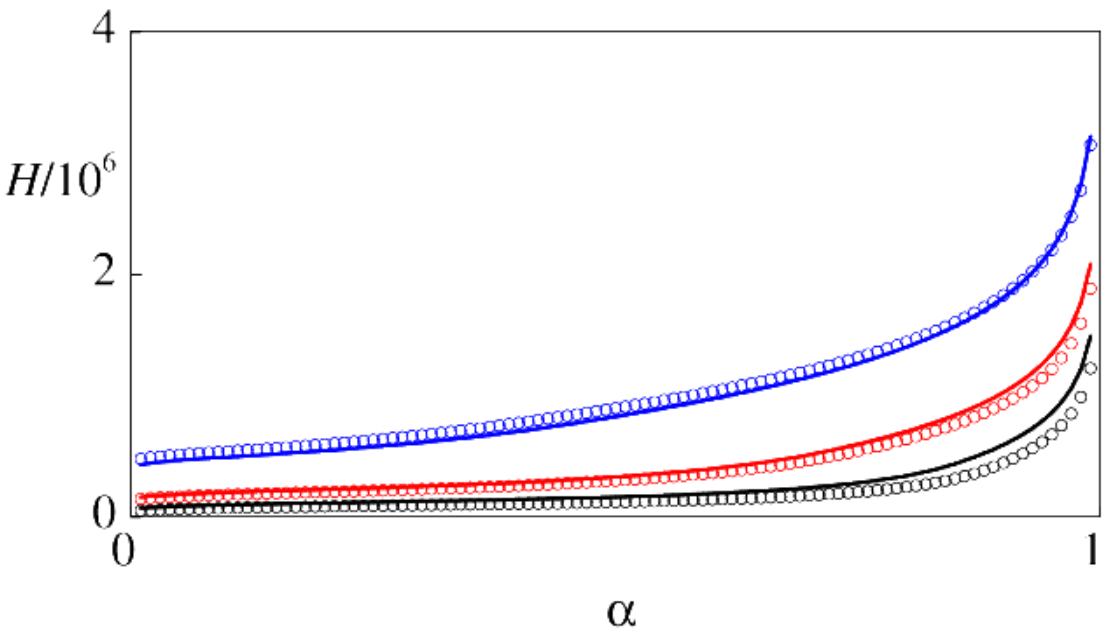

**Figure 5.** Computed HG risk measures $H = H_{\Phi,\alpha}$ as functions of $\alpha$. Legends represent nominal $\rho$ with $Y_{n-1} = \mathbb{E}[Y_n]/2$ (black line), nominal $\rho$ with $Y_{n-1} = \mathbb{E}[Y_n]$ (red line), nominal $\rho$ with $Y_{n-1} = 2\mathbb{E}[Y_n]$ (blue lines), $\rho \to 1.2\rho$ with $Y_{n-1} = \mathbb{E}[Y_n]/2$ (black circles), $\rho \to 1.2\rho$ with $Y_{n-1} = \mathbb{E}[Y_n]$ (red circles), and $\rho \to 1.2\rho$ with $Y_{n-1} = 2\mathbb{E}[Y_n]$ (blue circles).

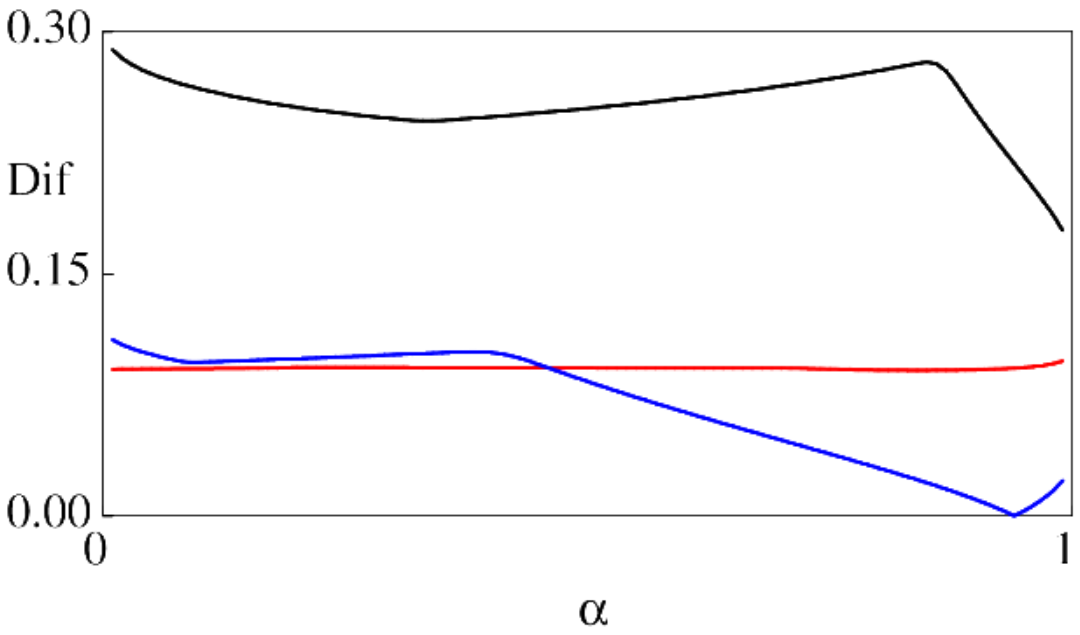

**Figure 6.** Computed relative difference (Dif) between the cases with nominal $\rho$ and $\rho \to 1.2\rho$ cases. Color legends represent $Y_{n-1} = \mathbb{E}[Y_n]/2$ (black), $Y_{n-1} = \mathbb{E}[Y_n]$ (red), and $Y_{n-1} = 2\mathbb{E}[Y_n]$ (blue).

# 5. Conclusion

This paper proposed a mathematical framework for modelling parametric insurance for natural resource management focusing on inland fisheries. A hybrid model was applied to describe the resource population dynamics, and the insurance metrics were presented along with proper Orlicz spaces. The tractability of the proposed model has been effectively utilized in its theoretical and computational investigations. We then pointed out that the proper Orlicz space is that with the Young function that behaves like $\exp\left(x^{1/2}\right)$ ($x \gg 1$) to deal with the heavy-tailed nature of the total fish count. The application study to Ayu in the Nagara River demonstrated how the model can be employed in realistic cases. Parameter dependence of the HG risk measure was computationally evaluated, and sensitivity analysis focusing on the conditional version was conducted as well. We demonstrated that the proposed framework is tractable in theory, and its computational implementation is possible by utilizing the bisection method, which is a common method for finding roots. This paper theoretically implied the risks inherent in contracts that impose no upper limit on payouts during years of high catch and suggested how an Orlicz-type framework based on a proper Young function allows for the determination of a finite reserve.

This paper addressed parametric insurance for a single year or two successive years, and these approaches can be extended to a multiyear version by considering dynamic risk evaluations [43], i.e., risk evaluations in the long run. Such an application would be important for studying parametric insurance under climate change scenarios. A potential challenge in this case is how to well-define the insurance metric and the development of an efficient computational scheme because the resulting model will be more complex than that proposed in this paper. Insurance metrics covering multiple fish species could also be a potential extension.

There are also challenges from the perspective of implementation. Our model focused exclusively on fisheries cooperatives; however, in reality, it is insurance companies that offer insurance products. The accumulation of research findings from the perspective of insurance companies can be essential for the implementation of parametric insurance. Furthermore, developing models tailored to different types of fishery resources is also a challenge because this study focused on Ayu; population dynamics and their observation schemes can be species specific. Nevertheless, we consider that the selection of an appropriate Orlicz space is essential when determining the insurance indices for parametric insurance covering fishery resources. Finally, the proposed insurance index is based on the observed upstream migration, which makes it verifiable. Meanwhile, the actual loss of a fishery cooperative could also depend on the in-river population during the fishing season, and the discrepancy between them, i.e., the basis risk, has not been addressed in this study. Quantifying it requires connecting the upstream migration model to the subsequent life history of the fish, which will be addressed in future research.

# Appendix

## A. Proof

### *Proof of the relationship (12)*

The proof is due to the following elementary calculation:

$$
\begin{aligned}
\left(\mathbb{CV}\left[S_n\right]\right)^2 &= \frac{\mathbb{V}\left[S_n\right]}{\left(\mathbb{E}\left[S_n\right]\right)^2} \\
&= \frac{\mathbb{E}\left[\left(Y_n I_n\right)^2 - \left(\mathbb{E}\left[Y_n\right]\mathbb{E}\left[I_n\right]\right)^2\right]}{\left(\mathbb{E}\left[I_n\right]\right)^2\left(\mathbb{E}\left[Y_n\right]\right)^2} \\
&= \frac{\mathbb{E}\left[I_n^2\right]\mathbb{E}\left[Y_n^2\right] - \left(\mathbb{E}\left[I_n\right]\right)^2\left(\mathbb{E}\left[Y_n\right]\right)^2}{\left(\mathbb{E}\left[I_n\right]\right)^2\left(\mathbb{E}\left[Y_n\right]\right)^2} \\
&= \frac{\left(\mathbb{V}\left[I_n\right] + \left(\mathbb{E}\left[I_n\right]\right)^2\right)\left(\mathbb{V}\left[Y_n\right] + \left(\mathbb{E}\left[Y_n\right]\right)^2\right)}{\left(\mathbb{E}\left[I_n\right]\right)^2\left(\mathbb{E}\left[Y_n\right]\right)^2} - 1 \\
&= \left(\left(\mathbb{CV}\left[I_n\right]\right)^2 + 1\right)\left(\left(\mathbb{CV}\left[Y_n\right]\right)^2 + 1\right) - 1.
\end{aligned}
\tag{36}
$$

Rearranging (36) completes the proof.

□

### *Proof of the relationship (13)*

First, by **Assumption 2**, we have

$$
\begin{aligned}
\mathrm{ACF}\left(j\right) &= \frac{\mathbb{E}\left[S_n S_{n+j} - \left(\mathbb{E}\left[S_n\right]\right)^2\right]}{\mathbb{E}\left[S_n^2 - \left(\mathbb{E}\left[S_n\right]\right)^2\right]} \\
&= \frac{\mathbb{E}\left[Y_n Y_{n+j} I_n I_{n+j} - \left(\mathbb{E}\left[Y_n\right]\mathbb{E}\left[I_n\right]\right)^2\right]}{\mathbb{E}\left[Y_n^2 I_n^2 - \left(\mathbb{E}\left[Y_n\right]\mathbb{E}\left[I_n\right]\right)^2\right]} \\
&= \frac{\mathbb{E}\left[Y_n Y_{n+j} - \left(\mathbb{E}\left[Y_n\right]\right)^2\right]}{\mathbb{E}\left[Y_n^2 I_n^2 - \left(\mathbb{E}\left[Y_n\right]\mathbb{E}\left[I_n\right]\right)^2\right]}\left(\mathbb{E}\left[I_n\right]\right)^2 \\
&= \frac{\mathbb{E}\left[Y_n Y_{n+j} - \left(\mathbb{E}\left[Y_n\right]\right)^2\right]}{\mathbb{E}\left[Y_n^2\right]\mathbb{E}\left[I_n^2\right] - \left(\mathbb{E}\left[Y_n\right]\mathbb{E}\left[I_n\right]\right)^2}\left(\mathbb{E}\left[I_n\right]\right)^2
\end{aligned}
\tag{37}
$$

because of the independence between $I_n, I_{n+1}$ and that between $Y_{\bullet}$ and $I_{\bullet}$. Eq. (3) in Gourieroux and Jasiak [47] shows

$$
\mathbb{E}\left[Y_n Y_{n+j} - \left(\mathbb{E}\left[Y_n\right]\right)^2\right] = \mathbb{V}\left[Y_n\right]\rho^j. \tag{38}
$$

We also have

$$
\begin{aligned}
\frac{\mathbb{E}\left[Y_n^2\right]\mathbb{E}\left[I_n^2\right]-\left(\mathbb{E}\left[Y_n\right]\mathbb{E}\left[I_n\right]\right)^2}{\left(\mathbb{E}\left[I_n\right]\right)^2} &= \frac{\left(\mathbb{V}\left[Y_n\right]+\left(\mathbb{E}\left[Y_n\right]\right)^2\right)\left(\mathbb{V}\left[I_n\right]+\left(\mathbb{E}\left[I_n\right]\right)^2\right)-\left(\mathbb{E}\left[Y_n\right]\mathbb{E}\left[I_n\right]\right)^2}{\left(\mathbb{E}\left[I_n\right]\right)^2} \\
&= \left(\mathbb{E}\left[Y_n\right]\right)^2\left(\left(1+\left(\mathbb{CV}\left[Y_n\right]\right)^2\right)\left(1+\left(\mathbb{CV}\left[I_n\right]\right)^2\right)-1\right).
\end{aligned}
\tag{39}
$$

Combining (37)-(39) along with (12) completes the proof:

$$
\begin{aligned}
\mathrm{ACF}(j) &= \frac{\mathbb{V}\left[Y_n\right]}{\left(\mathbb{E}\left[Y_n\right]\right)^2\left(\left(1+\left(\mathbb{CV}\left[Y_n\right]\right)^2\right)\left(1+\left(\mathbb{CV}\left[I_n\right]\right)^2\right)-1\right)}\rho^j \\
&= \frac{\left(\mathbb{CV}\left[Y_n\right]\right)^2}{\left(1+\left(\mathbb{CV}\left[Y_n\right]\right)^2\right)\left(1+\left(\mathbb{CV}\left[I_n\right]\right)^2\right)-1}\rho^j \\
&= \frac{\left(\mathbb{CV}\left[Y_n\right]\right)^2}{\left(\mathbb{CV}\left[S_n\right]\right)^2}\rho^j.
\end{aligned}
\tag{40}
$$

### ***Proof of Lemma 1***

Throughout this proof, without any loss of generality, we set $\tau_n = 0$ and omit the subscripts and superscripts “$n$”. We set the auxiliary process

$$
U_t = \int_0^t X_s \mathrm{d}s. \tag{41}
$$

Consider the following conditional expectation: for any $t \in [0,T]$ and $x,u \geq 0$,

$$
\Xi(t,x,u) = \mathbb{E}\left[\exp(U_T)\middle|(X_t,U_t)=(x,u)\right]. \tag{42}
$$

Formally applying the Feynman–Kac argument (e.g., Theorem 7.6 in Chapter 5 of Karatzas and Shreve [60]) to $\Xi$ yields the backward Kolmogorov equation

$$
\frac{\partial \Xi}{\partial t} + x\frac{\partial \Xi}{\partial u} + \left(a_t - \frac{b}{T-t}x\right)\frac{\partial \Xi}{\partial x} + \frac{\sigma_t^2}{2}\frac{b}{T-t}x\frac{\partial^2 \Xi}{\partial x^2} = 0, \quad t \in [0,T) \text{ and } x,u > 0 \tag{43}
$$

subject to the terminal condition $\Xi_{t=T} = e^{\lambda u}$. Guessing the solution of the form with some time-dependent coefficients $f_t, g_t, h_t$,

$$
\Xi(t,x,u) = \exp(f_t x + g_t u + h_t), \tag{44}
$$

and substituting this into (43) after some elementary calculations yields

$$
\frac{\mathrm{d}f_t}{\mathrm{d}t} - \frac{b}{T-t}f_t + \frac{\sigma_t^2}{2}\frac{b}{T-t}f_t^2 + \lambda = 0, \quad t \in [0,T), \tag{45}
$$

$$
\frac{\mathrm{d}h_t}{\mathrm{d}t} = -a_t f_t, \quad t \in [0,T), \tag{46}
$$

and $g_t = \lambda$, along with the terminal conditions $f_T = 0$ and $h_T = 0$. Because the left-hand side of (22) is identical to $\Phi(0,0,0)$ and $a$ is bounded due to **Assumption 1**, it suffices to investigate whether $f$ blows up.

A Sturm–Liouville (SL) equation is associated with the Riccati equation (45). Indeed, applying the transformation of variables

$$f_t = \left( \frac{\sigma_t^2}{2} \frac{b}{T-t} \right)^{-1} \frac{1}{F_t} \frac{\mathrm{d}F_t}{\mathrm{d}t} \tag{47}$$

obtains the singular SL equation

$$\frac{\mathrm{d}}{\mathrm{d}t}\left( P_t \frac{\mathrm{d}F_t}{\mathrm{d}t} \right) + \lambda Q_t F_t = 0 \tag{48}$$

with $P_t = \dfrac{2(T-t)^{b+1}}{b\sigma_t^2} > 0$ and $Q_t = (T-t)^b > 0$. We use **Lemma 2**, which is proven later.

***Lemma 2***

*A solution $F = w \in C([0,T]) \cap C^1([0,T))$ to the SL equation (48) with $w(T) = 1$ and $\left( P_t \dfrac{\mathrm{d}w}{\mathrm{d}t} \right) \underset{t \to T-0}{\to} 0$ is called a regular solution. The regular solution uniquely exists for each $\lambda \geq 0$. Moreover, $P_t \dfrac{\mathrm{d}w_t}{\mathrm{d}t}$ is continuous up to $t = T$.*

Regular solutions corresponding to $\lambda = \lambda_1, \lambda_2$ are denoted by $w = w_1, w_2$, respectively. We define the Wronskian

$$W(t, w_1, w_2) = w_{1,t} P_t \frac{\mathrm{d}w_{2,t}}{\mathrm{d}t} - w_{2,t} P_t \frac{\mathrm{d}w_{1,t}}{\mathrm{d}t} \quad \text{with} \quad \frac{\mathrm{d}W}{\mathrm{d}t} = (\lambda_1 - \lambda_2) Q w_1 w_2 \quad t \in (0,T). \tag{49}$$

By **Lemma 2** and **Assumption 1**, we have $\lim\limits_{t \to T-0} W(t, w_1, w_2) = 0$; indeed, by $w_1, w_2 \in C([0,T])$,

$$\left| W(t, w_1, w_2) \right| \leq O\left( (T-t)^{b+1} \right) \underset{t \to T-0}{\to} 0. \tag{50}$$

We set

$$\lambda^* = \inf \left\{ \lambda : w \text{ has zeros in } [0,T] \right\} \tag{51}$$

and the corresponding $w$ is denoted by $w^*$. Note that this $\lambda^*$ is identical to

$$\lambda^* = \inf \left\{ \lambda : w(0) = 0 \right\} \tag{52}$$

due to the central equality in (55). Then, the vanishing argument about the Wronskian made above combined with Sturm’s theorem (Theorem 9.39 in Teschl [65]) shows that any $w$ with $\lambda > \lambda^*$ vanishes at some point in $(0,T)$ (in the present case, $w$ cannot be a multiple of $w^*$ because $(\lambda - \lambda^*) Q_t \neq 0$). If $\lambda = 0$, then the regular solution is the constant solution $w \equiv 1$. Because $w$ continuously depends on $\lambda$ (due to continuous dependence on the Volterra equation (62)), $w$ does not have any zeros in $[0,T]$ if $0 \leq \lambda < \lambda^*$.

We also show that $\lambda^* < +\infty$. To show this, consider the auxiliary SL equation

$$\frac{\mathrm{d}^2 w_t}{\mathrm{d}t^2} + \lambda \frac{Q'}{P'} w_t = 0, \quad t \in [T/4, T/2] \tag{53}$$

with

$$P' = \max_{T/4 \le t \le T/2} P_t \left( \le \frac{2T^{b+1}}{b \min_{T/4 \le t \le T/2} \sigma_t^2} \right) \text{ and } Q' = \min_{T/4 \le t \le T/2} Q_t = (T/2)^b. \tag{54}$$

Note that $\min_{T/4 \le t \le T/2} \sigma_t^2 > 0$ by **Assumption 1**. Applying Theorem 5.20 in Teschl [73] shows that, for sufficiently large $\lambda > 0$, any regular solutions associated with the auxiliary equation (53) (sine curve with the wavenumber proportional to $\sqrt{\lambda Q' / P'}$) vanish in $(T/4, T/2)$ more than once; this implies that, for large $\lambda > 0$, the corresponding regular solution to the SL equation (48) vanishes at least once in $(0, T)$. This shows $\lambda^* < +\infty$.

For each fixed $\lambda < \lambda^*$, we show that the desired solution $f$ to the Riccati equation (45) is given through (47) along with the corresponding regular solution $w$ to the SL equation (48). Indeed, we have $w > 0$ in this case, and the left-hand side of (47) is well-defined for all $t \in (0, T)$. Integrating (48) with $F = w$ between $t \in (0, T)$ and $T$ yields

$$0 \le P_t \frac{\mathrm{d}w_t}{\mathrm{d}t} = \lambda \int_t^T Q_s w_s \mathrm{d}s \le C\lambda (T-t)^{b+1} \tag{55}$$

with some constant $C > 0$, showing that

$$\frac{\mathrm{d}w_t}{\mathrm{d}t} \le C\lambda \frac{(T-t)^{b+1}}{P_t} = \frac{C\lambda b \sigma_t^2}{2} < +\infty \tag{56}$$

as well as

$$f_t = \frac{2(T-t)}{b\sigma_t^2} \frac{1}{w_t} \frac{\mathrm{d}w_t}{\mathrm{d}t} \to 0 \text{ as } t \to T, \tag{57}$$

and hence the corresponding $f$ satisfies $f_T = 0$. For $\varepsilon > 0$ with $t < T - \varepsilon$, by the affine transform formula for time-inhomogeneous affine processes (Filipović [74]; see also Theorem 2.6 in Kallsen and Muhle-Karbe [75]), the process $\Xi(t, X_t, U_t)$ is a true martingale on $[t, T-\varepsilon]$:

$$\mathbb{E}\left[ \exp\left( \lambda \int_t^{T-\varepsilon} X_s \mathrm{d}s \right) \middle| X_t \right] = \exp\left( h_t^\varepsilon + f_t^\varepsilon X_t \right). \tag{58}$$

Here, $h^\varepsilon, f^\varepsilon$ ($0 \le t \le T - \varepsilon$) satisfy (45)-(46) with the terminal values 0 prescribed at $t = T - \varepsilon$ (the equation of $g_t$ remains the same). As $\varepsilon \to 0$, the left-hand side of (58) increases monotonically because $X \ge 0$. Moreover, we can use a time-backward version of Theorem 2.2 in Teschl [73] because the time-dependent coefficients of (45) are continuous on each $[t, T-\varepsilon]$ and the right-hand side is locally Lipschitz continuous in solution. Then, we obtain $f_{T-\varepsilon} > 0 = f_{T-\varepsilon}^\varepsilon$, and hence $f^\varepsilon \le f$ on $[t, T-\varepsilon]$ because these two solutions do not intersect. We also have $f^{\varepsilon_1} \ge f^{\varepsilon_2}$ for $\varepsilon_1 < \varepsilon_2$, and hence $f^\varepsilon$ is nonincreasing in $\varepsilon > 0$. Moreover, $f^{\varepsilon} \geq 0$, since at any point where $f^{\varepsilon} = 0$ the right-hand side of (45) equals $-\lambda < 0$, so that $f^{\varepsilon}$ cannot cross zero backward in time. Therefore, $f^{\varepsilon}$ converges to a bounded limit that solves (45) with the terminal condition $f_T = 0$, which coincides with the desired $f$ by the uniqueness of the regular solution of **Lemma 2**. As a byproduct, we obtain $h_t^{\varepsilon} = \int_t^{T-\varepsilon} a_s f_s^{\varepsilon} \mathrm{d}s \to h_t$. The monotone convergence theorem therefore gives

$$\mathbb{E}\left[\left.\exp\left(\lambda \int_t^T X_s \mathrm{d}s\right)\right| X_t\right] = \exp\left(h_t + f_t X_t\right). \tag{59}$$

Using (59), we obtain

$$\begin{aligned}
\mathbb{E}\left[\exp(\lambda I)\right] &\geq \mathbb{E}\left[\exp\left(\lambda \int_t^T X_s \mathrm{d}s\right)\right] \\
&= \mathbb{E}\left[\mathbb{E}\left[\left.\exp\left(\lambda \int_t^T X_s \mathrm{d}s\right)\right| X_t\right]\right] \\
&= \mathbb{E}\left[\exp\left(h_t + f_t X_t\right)\right] \\
&= \exp(h_t) \mathbb{E}\left[\exp\left(f_t X_t\right)\right] \underset{t \to t_0 + 0}{\to} +\infty,
\end{aligned} \tag{60}$$

the last line being due to $\mathbb{P}\left(X_{t_0} > 0\right) > 0$ (since $a_{t_0} > 0$) and Fatou’s lemma

$$\liminf_{t \searrow t_0} \mathbb{E}\left[\exp\left(f_t X_t\right)\right] \geq \mathbb{E}\left[\liminf_{t \searrow t_0} \exp\left(f_t X_t\right)\right] = +\infty. \tag{61}$$

Moreover, we have $\exp(h_t) \geq 1$ because $h_t = \int_t^T a_s f_s \mathrm{d}s \geq 0$ due to $f \geq 0$, which completes the proof.

□

### ***Proof of Lemma 2***

For any $w \in C([0,T])$, we set $\|w\|_{\infty} = \max_{0 \leq t \leq T} |w_t|$. Combining the SL equation (48) and the assumptions of **Lemma 2** yields the linear Volterra equation

$$w_t = 1 - \lambda \int_t^T \frac{1}{P_s} \left(\int_s^T Q_m w_m \mathrm{d}m\right) \mathrm{d}s \equiv 1 + \Psi(t, w). \tag{62}$$

Due to **Assumption 1**, we have, for some constant $C > 0$,

$$\int_t^T \frac{1}{P_s} \left(\int_s^T Q_m \mathrm{d}m\right) \mathrm{d}s \leq C \int_t^T \frac{1}{(T-s)^{b+1}} \left(\int_s^T (T-m)^b \mathrm{d}m\right) \mathrm{d}s \leq \frac{C}{b+1}(T-t). \tag{63}$$

We therefore obtain, for any $w \in C([0,T])$,

$$\left|\Psi(t,w)\right| \leq \frac{\lambda C T}{b+1} \|w\|_{\infty}. \tag{64}$$

For any $w \in C([0,T])$, by induction, we obtain

$$\left|\Psi^{(k)}(t,w)\right| = \left|\Psi\left(t, \Psi^{(k-1)}(t,w)\right)\right| \leq \frac{1}{k!} \left(\frac{\lambda C}{b+1}\right)^k \|w\|_{\infty} (T-t)^k, \quad k = 1,2,3,... \tag{65}$$

with $\Psi^{(k)}(t,w) = \Psi\left(t, \Psi^{(k-1)}(t,w)\right)$ ($k = 1,2,3,...$) and $\Psi^{(0)}(t,w) = w_t$. Indeed, for any integer $k \geq 1$, we obtain

$$
\begin{aligned}
\left|\Psi^{(k)}(t,w)\right| &\leq \lambda C \int_t^T \frac{1}{(T-s)^{b+1}} \left( \int_s^T (T-m)^b \left|\Psi^{(k-1)}(m,w)\right| \mathrm{d}m \right) \mathrm{d}s \\
&\leq \lambda C \int_t^T \frac{1}{(T-s)^{b+1}} \left( \int_s^T (T-m)^b \frac{1}{(k-1)!} \left( \frac{\lambda C}{b+1} \right)^{k-1} \|w\|_\infty (T-m)^{k-1} \mathrm{d}m \right) \mathrm{d}s \\
&\leq \frac{1}{(k-1)!} \left( \frac{\lambda C}{b+1} \right)^{k-1} \lambda C \|w\|_\infty \int_t^T \frac{1}{(T-s)^{b+1}} \left( \int_s^T (T-m)^{b+k-1} \mathrm{d}m \right) \mathrm{d}s \\
&= \frac{1}{(k-1)!} \left( \frac{\lambda C}{b+1} \right)^{k-1} \frac{\lambda C}{b+k} \|w\|_\infty \int_t^T (T-s)^{k-1} \mathrm{d}s \\
&= \frac{1}{k!} \left( \frac{\lambda C}{b+1} \right)^{k-1} \frac{\lambda C}{b+k} \|w\|_\infty (T-t)^k \\
&\leq \frac{1}{k!} \left( \frac{\lambda C}{b+1} \right)^k \|w\|_\infty (T-t)^k .
\end{aligned}
\tag{66}
$$

Then, as for Proof of Theorem 9.1 in Teschl [65], we obtain that the unique solution $w \in C([0,T])$ to the Volterra equation (62) is given by the Neumann series

$$
w_t = \sum_{k=0}^{\infty} \Psi^{(k)}(t,1). \tag{67}
$$

The regularity properties, e.g., $w$ is continuous on $[0,T]$ and $C^1$ on $[0,T)$, and $P_t \dfrac{\mathrm{d}w_t}{\mathrm{d}t}$ is continuous up to $t = T$, follow automatically from the form of the Volterra equation (62).

□

***Proof of Proposition 1***

Note the conditioning $\mathbb{E}\left[e^{\lambda S_n}\right] = \mathbb{E}\left[\mathbb{E}\left[e^{\lambda y I_n} \middle| y = Y_n\right]\right]$. By (10), we have $\mathbb{P}\left(Y_n > \lambda^* / \lambda\right) > 0$ for any $\lambda > 0$, and $\mathbb{E}\left[e^{\lambda y I_n}\right] = +\infty$ for $\lambda y > \lambda^*$ by **Lemma 1**. This completes the proof.

□

***Proof of Proposition 2***

The second statement immediately follows from **Definition 3**. It therefore suffices to prove the first statement.

For any $y, z > 0$, we have

$$
\mathbb{P}(S_n > y) = \mathbb{P}(Y_n I_n > y) \leq \mathbb{P}(I_n > z) + \mathbb{P}(Y_n > y / z) \tag{68}
$$

because the event $\{I_n > z\}$ or $\{Y_n > y/z\}$ occurs when $S_n > y$. We evaluate the last two probabilities in (68). For the first probability in (68), by **Lemma 1**, for $\lambda < \lambda^*$, we obtain the following estimate due to Markov’s inequality (Theorem 5.11 in Klenke [76]):

$$\mathbb{P}\left(e^{\lambda I_n} > z'\right) \le \frac{\mathbb{E}\left[e^{\lambda I_n}\right]}{z'} \quad \text{for any } z' > 0. \tag{69}$$

Taking $z' = e^{\lambda z}$ in (69) yields

$$\mathbb{P}\left(I_n > z\right) = \mathbb{P}\left(e^{\lambda I_n} > e^{\lambda z}\right) \le \mathbb{E}\left[e^{\lambda I_n}\right] e^{-\lambda z}. \tag{70}$$

For the second probability in (68), the stationarity assumption about $Y_n$ implies that it follows a gamma distribution, and hence, there exists a sufficiently large constant $C > 0$ such that

$$\mathbb{P}\left(Y_n > y/z\right) \le C e^{-\frac{y}{Cz}}, \tag{71}$$

which follows from the form of the Laplace transform of $Y_n$, which is a gamma random variable, along with Markov’s inequality as in (69)-(70). Combining (68), (70), and (71) yields

$$\mathbb{P}\left(S_n > y\right) \le \mathbb{E}\left[e^{\lambda I_n}\right] e^{-\lambda z} + C e^{-\frac{y}{Cz}}. \tag{72}$$

Choosing $z = \sqrt{y/(\lambda C)}$ yields that there exists a sufficiently large constant $C' > 0$ such that

$$\mathbb{P}\left(S_n > y\right) \le C' e^{-\frac{1}{C'}\sqrt{y}}. \tag{73}$$

Now, we have

$$\mathbb{E}\left[\Phi^{(1/2)}\left(\frac{S_n}{h_0}\right)\right] = \int_0^{+\infty} \left(\Phi^{(1/2)}\right)'(y) \mathbb{P}\left(\frac{S}{h_0} > y\right) \mathrm{d}y. \tag{74}$$

Here, $\left(\Phi^{(1/2)}\right)'$ is the derivative of $\Phi^{(1/2)}$ that exists almost everywhere for $y > 0$, and we used the identity

$$\Phi^{(1/2)}\left(\frac{S_n}{h_0}\right) = \int_0^{\frac{S_n}{h_0}} \left(\Phi^{(1/2)}\right)'(y) \mathrm{d}y = \int_0^{\infty} \left(\Phi^{(1/2)}\right)'(y) \mathbb{I}\left(\frac{S_n}{h_0} > y\right) \mathrm{d}y. \tag{75}$$

Taking the expectation of (75) yields (74).

Now, by (24) and (73), the integrand on the right-hand side of (74) behaves asymptotically as, up to multiplicative constants,

$$\frac{1}{\sqrt{y}} \exp\left(-\left(\frac{\sqrt{h_0}}{C'} - 1\right)\sqrt{y}\right) \quad \text{for } y >> 1. \tag{76}$$

We can choose a sufficiently large $h_0$ so that $h_0 > (C')^2$ because $h_0$ is independent of $C'$. By (74) and (76), we obtain (25) for such a choice of $h_0$, and this completes the proof.

□

***Proof about the relationship* (31)**

It suffices to show

$$\frac{\mathrm{d}}{\mathrm{d}x}\pi_{\Phi,\alpha}\left((L-x)_+\right) = \frac{\mathrm{d}h_x}{\mathrm{d}x} = -\mathbb{E}\left[\mathbb{I}(L>x)\Phi'\left(\frac{(L-x)_+}{h_x}\right)\right] \Bigg/ \mathbb{E}\left[\frac{(L-x)_+}{h_x}\Phi'\left(\frac{(L-x)_+}{h_x}\right)\right]. \tag{77}$$

We have

$$\begin{aligned}
0 &= \frac{\mathrm{d}}{\mathrm{d}x}\mathbb{E}\left[\Phi\left(\frac{(L-x)_+}{h_x}\right)\right] \\
&= \mathbb{E}\left[\frac{\mathrm{d}}{\mathrm{d}x}\left(\frac{(L-x)_+}{h_x}\right)\Phi'\left(\frac{(L-x)_+}{h_x}\right)\right] \\
&= \mathbb{E}\left[\left(-\frac{\mathbb{I}(L>x)}{h_x} - \frac{(L-x)_+}{h_x^2}\frac{\mathrm{d}h_x}{\mathrm{d}x}\right)\Phi'\left(\frac{(L-x)_+}{h_x}\right)\right] \\
&= -\frac{1}{h_x}\left\{\mathbb{E}\left[\mathbb{I}(L>x)\Phi'\left(\frac{(L-x)_+}{h_x}\right)\right] + \frac{\mathrm{d}h_x}{\mathrm{d}x}\mathbb{E}\left[\frac{(L-x)_+}{h_x}\Phi'\left(\frac{(L-x)_+}{h_x}\right)\right]\right\}.
\end{aligned} . \tag{78}$$

The exchange between differentiation and expectation is allowed due to dominated convergence. Rearranging (78) along with $h_x = \pi_{\Phi,\alpha}\left((L-x)_+\right)$ completes the proof.

□

## B. Normalization of CIR bridge

Yoshioka [31] identified a CIR bridge for the normalized daily fish count $\hat{X}_t$, which is $\frac{\Delta T}{S_n}X_t^{(n)}$ ($\Delta T = 1$ (day)) in our context and the migration duration being normalized to the unit interval $[0,1]$; the normalized CIR bridge reads

$$\mathrm{d}\hat{X}_t = \left(\hat{a}_t - \frac{\hat{b}}{1-t}\hat{X}_t\right)\mathrm{d}t + \hat{\sigma}_t\sqrt{\frac{\hat{b}}{1-t}\hat{X}_t}\,\mathrm{d}B_t^{(n)}, \quad 0<t<1 \tag{79}$$

where the coefficients $\hat{a}_t$ are determined through $\hat{\sigma}_t$, the governing equation of the average and variance of the normalized unit-time fish count $\hat{X}_t$:

$$\hat{a}_t = \frac{\mathrm{d}}{\mathrm{d}t}\mathbb{E}\left[\hat{X}_t\right] + \frac{\hat{b}}{1-t}\mathbb{E}\left[\hat{X}_t\right] \tag{80}$$

and

$$\hat{\sigma}_t^2 = \frac{1-t}{\hat{b}}\frac{1}{\mathbb{E}\left[\hat{X}_t\right]}\left(\frac{\mathrm{d}}{\mathrm{d}t}\mathbb{V}\left[\hat{X}_t\right] + \frac{2\hat{b}}{1-t}\mathbb{V}\left[\hat{X}_t\right]\right). \tag{81}$$

The average $\mathbb{E}\left[\hat{X}_t\right]$ and variance $\mathbb{V}\left[\hat{X}_t\right]$ have been fitted through the moment-matching method with the assumed models

$$\mathbb{E}\left[\hat{X}_t\right] = At^{m_0}(1-t)^{m_1} \quad \text{and} \quad \mathbb{V}\left[\hat{X}_t\right] = Vt^{p_0}(1-t)^{p_1} \tag{82}$$

with parameters $A, V, m_0, m_1, p_0, p_1 > 0$. The remaining parameter $\hat{b}$ has been fitted through the autocorrelation of $\hat{X}_t$. The fitted parameter values are summarized in **Table B1**, with which **Assumption 1** is verified.

For the normalized CIR bridge, if we set

$$\hat{I}_n = \int_0^1 \hat{X}_s \mathrm{d}s, \tag{83}$$

then, we obtain

$$\mathbb{E}\left[\hat{I}_n\right] = \int_0^1 \mathbb{E}\left[\hat{X}_s\right] \mathrm{d}s = A\int_0^1 s^{m_0}(1-s)^{m_1} \mathrm{d}s = AB(m_0+1, m_1+1) = A\frac{\Gamma(m_0+1)\Gamma(m_1+1)}{\Gamma(m_0+m_1+2)}, \tag{84}$$

where $B$ is the beta function. This implies that the desired normalization $m_n = \hat{m} = 1$ is obtained if we consider another normalized fish count

$$\tilde{X}_t = \frac{\Gamma(m_0+m_1+2)}{A\Gamma(m_0+1)\Gamma(m_1+1)}\hat{X}_t. \tag{85}$$

We use this $\tilde{X}_t$ as $X_t$ in **Section 4** so that **Assumption 2** is satisfied with $\hat{m} = 1$. In this paper, this normalization is carried out numerically in each computation.

Finally, the normalization by the annual total removes the interannual scale from the daily fish count dynamics, so that the identified CIR bridge describes the within-season dynamics of the migration, namely the mean, variance, and autocorrelation of the normalized daily fish count. The interannual scale is modelled separately by the ARG process, which is the reason for the hybrid structure of the proposed model.

**Table B1.** Parameter values of the normalized CIR bridge: taken from Yoshioka [31].

| Parameter | Daily |
| --- | --- |
| $A$ | 1.898E+04 |
| $V$ | 1.475E+04 |
| $m_0$ | 1.137E+01 |
| $m_1$ | 8.361E+00 |
| $p_0$ | 1.391E+01 |
| $p_1$ | 1.032E+01 |
| $\hat{b}$ | 6.190E+01 |

## C. Numerical method

The initial intervals of the bisection methods were determined from the samples rather than fixed in advance. For the inner problem, with $(L-x)_+$, we use

$$h_{\mathrm{lo}} = \frac{\mathbb{E}\left[(L-x)_+\right]}{\Phi^{-1}(1-\alpha)} \quad \text{and} \quad h_{\mathrm{hi}} = \max\left\{\max(L-x)_+, \frac{\mathbb{E}\left[(L-x)_+\right]}{1-\alpha}\right\} \tag{86}$$

where the lower bound $h_{\mathrm{lo}}$ follows from Jensen’s inequality and the upper bound $h_{\mathrm{hi}}$ from $\Phi(z) \leq z$ for $z \in [0,1]$, which holds because $\Phi$ is convex with $\Phi(0) = 0$ and $\Phi(1) = 1$; hence the root is always bracketed. For the outer problem, the upper bound was set to the maximum of the loss samples, at which $\frac{\mathrm{d}}{\mathrm{d}x}(x + h_x) > 0$, and the lower bound was decreased from the minimum of the loss samples until $\frac{\mathrm{d}}{\mathrm{d}x}(x + h_x)$ became negative. Both inner and outer bisections are terminated if the interval length becomes smaller than $10^{-12}$.

Alternatively, one may employ another numerical method for computing HG risk measures, such as a gradient descent method. We also examined this method and confirmed that the results obtained are the same; however, the convergence speed of the gradient method seems to be much slower than that of the bisection method. In fact, for the power-type $\Phi$, the computational steps required were at most $O(10^2)$ for both inner and outer bisections, while it was more than $O(10^5)$ or even worse for the gradient descent method. Additionally, finding a good initial condition is an issue for efficiently implementing the gradient descent method.

Also, for the power type $\Phi$, choosing $p$ closer to 1 yields a convergence toward a finite value, e.g., for $\alpha = 0.8$, we have 802,712 ($p = 1.01$), 800,561 ($p = 1.001$), 800,345 ($p = 1.0001$), and 800,323 ($p = 1.00001$). The estimated error is $O(p-1)$ for the examined range of $p$.

We checked that using 4,000,000 sample paths (generated by the nonnegativity-preserving numerical scheme [30]) is sufficient for our purpose, as shown in **Figure C1**, where the two plots almost coincide. The maximum relative difference is 0.3% attained at $\alpha = 0.99$, and the minimum is 0.003% attained at $\alpha = 0.01$. These errors are considered sufficiently small for the purpose of this paper.

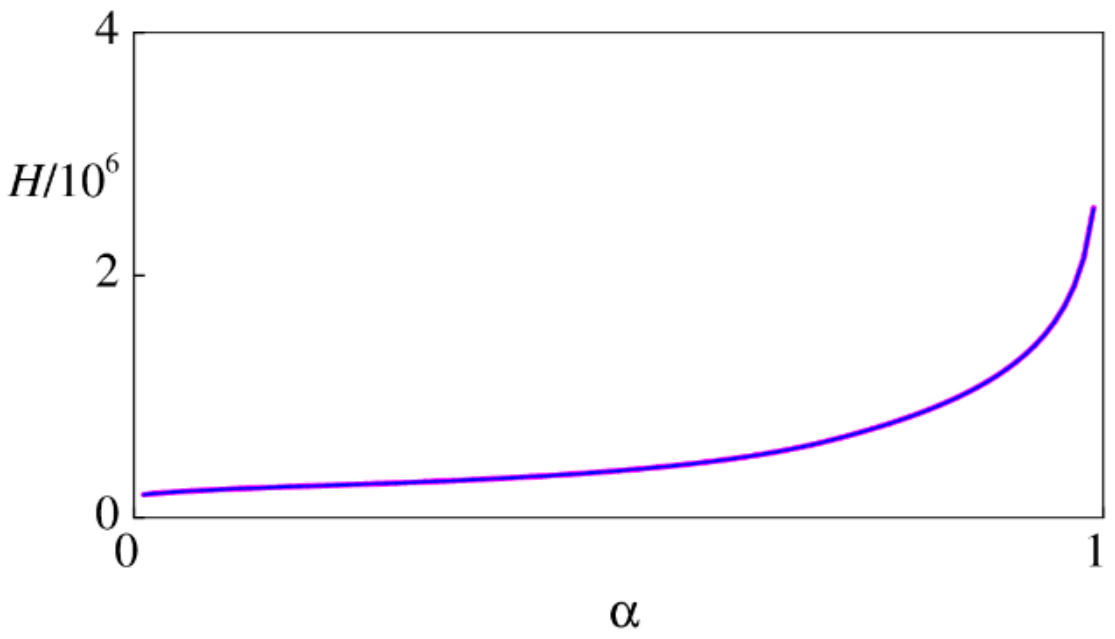

**Figure C1.** Comparison of the HG risk measures $H$ with $\Phi = \Phi^{(1/2)}$: 1,000,000 samples (magenta) and 4,000,000 samples (blue).

## D. Supplementary data

**Table D1** summarizes the dates of start and end, migration duration, and total fish count each year, which were used for the identification of the ARG process in this paper.

**Table D1.** Dates of start and end, migration duration, and total fish count each year. The same data have been presented in Yoshioka [31]. For the daily fish count, see also the same literature.

| Year | Start date | End date | Duration (day) | Fish count |
| --- | --- | --- | --- | --- |
| 2025 | 2-Mar | 28-Jun | 119 | 1,318,281 |
| 2024 | 28-Feb | 26-Jun | 120 | 1,236,102 |
| 2023 | 22-Feb | 28-Jun | 127 | 852,596 |
| 2022 | 22-Feb | 30-Jun | 129 | 224,397 |
| 2021 | 13-Feb | 30-Jun | 138 | 403,459 |
| 2020 | 13-Feb | 30-Jun | 139 | 812,342 |
| 2019 | 4-Mar | 28-Jun | 117 | 592,439 |
| 2018 | 21-Feb | 28-Jun | 128 | 847,565 |
| 2017 | 1-Mar | 24-Jun | 116 | 1,171,928 |
| 2016 | 17-Feb | 30-Jun | 135 | 702,028 |
| 2015 | 10-Mar | 28-Jun | 111 | 957,706 |
| 2014 | 5-Mar | 30-Jun | 118 | 608,661 |
| 2013 | 4-Mar | 30-Jun | 119 | 993,089 |
| 2012 | 13-Feb | 29-Jun | 138 | 590,157 |
| 2011 | 24-Feb | 30-Jun | 127 | 841,043 |
| 2010 | 25-Feb | 30-Jun | 126 | 471,415 |
| 2009 | 12-Feb | 30-Jun | 139 | 2,174,478 |
| 2008 | 13-Feb | 28-Jun | 137 | 2,695,955 |
| 2007 | 16-Feb | 30-Jun | 135 | 785,887 |
| 2006 | 20-Feb | 29-Jun | 130 | 130,024 |
| 2005 | 26-Feb | 29-Jun | 124 | 70,157 |
| 2004 | 8-Feb | 29-Jun | 143 | 315,018 |
| 2003 | 12-Feb | 16-Jun | 125 | 437,693 |

# References

[1] Buma, B., Gordon, D. R., Kleisner, K. M., Bartuska, A., Bidlack, A., DeFries, R., ... & Hamburg, S. P. (2024). Expert review of the science underlying nature-based climate solutions. Nature Climate Change, 14(4), 402-406. https://doi.org/10.1038/s41558-024-01960-0

[2] McCarthy, M. A. (2014). Contending with uncertainty in conservation management decisions. Annals of the New York Academy of Sciences, 1322(1), 77-91. https://doi.org/10.1111/nyas.12507

[3] Malchow, A. K., & Hartig, F. (2026). Calibration, sensitivity and uncertainty analysis of complex ecological models—a review. Ecology Letters, 29(4), e70375. https://doi.org/10.1111/ele.70375

[4] Mahul, O. (1999). Optimum area yield crop insurance. American Journal of Agricultural Economics, 81(1), 75-82. https://doi.org/10.2307/1244451

[5] Skees, J. R., Black, J. R., & Barnett, B. J. (1997). Designing and rating an area yield crop insurance contract. American journal of agricultural economics, 79(2), 430-438. https://doi.org/10.2307/1244141

[6] Bill-Weilandt, A., Lallemant, D., Chan, V., Patel, M. R., & Hamel, P. (2026). A systematic review of nature-positive climate risk transfer and financing instruments. Communications Earth & Environment, 7(1), 318. https://doi.org/10.1038/s43247-026-03388-0

[7] Rowland, P. I., de Paula Costa, M. D., Macreadie, P. I., & Wartman, M. (2025). Review of methods for quantifying the benefits of coastal wetlands in absorbing and buffering extreme weather event impacts on coastal infrastructure. Ecosystem Services, 73, 101722. https://doi.org/10.1016/j.ecoser.2025.101722

[8] Storlazzi, C. D., Reguero, B. G., Alkins, K. C., Shope, J. B., Gaido-Lassarre, C., Viehman, T. S., & Beck, M. W. (2025). Hybrid coral reef restoration can be a cost-effective nature-based solution to provide protection to vulnerable coastal populations. Science Advances, 11(3), eadn4004. https://doi.org/10.1126/sciadv.adn4004

[9] Sethi, S. A. (2010). Risk management for fisheries. Fish and Fisheries, 11(4), 341-365. https://doi.org/10.1111/j.1467-2979.2010.00363.x

[10] Mumford, J. D., Leach, A. W., Levontin, P., & Kell, L. T. (2009). Insurance mechanisms to mediate economic risks in marine fisheries. ICES Journal of Marine Science, 66(5), 950-959. https://doi.org/10.1093/icesjms/fsp100

[11] Reimer, M. N., Rogers, A., & Sanchirico, J. N. (2025). Managing for adaptive capacity in climate-ready fisheries. Marine Policy, 174, 106601. https://doi.org/10.1016/j.marpol.2025.106601

[12] Watson, J. R., Spillman, C. M., Little, L. R., Hobday, A. J., & Levin, P. S. (2023). Enhancing the resilience of blue foods to climate shocks using insurance. ICES Journal of Marine Science, 80(10), 2457-2469. https://doi.org/10.1093/icesjms/fsad175

[13] Deinet, S., Scott-Gatty, K., Rotton, H., Twardek, W.M., Marconi, V., McRae, L., Baumgartner, L.J., Brink, K., Claussen, J.E., Cooke, S.J., Darwall, W., Eriksson, B.K., Garcia de Leaniz, C., Hogan, Z., Royte, J., Silva, L.G.M., Thieme, M.L., Tickner, D., Waldman, J., ... Berkhuysen, A. (2020). The Living Planet Index (LPI) for migratory freshwater fish: Technical Report. World Fish Migration Foundation. https://pure.rug.nl/ws/portalfiles/portal/130829826/LPI_report_2020.pdf

[14] Nakamura, T. (2017). Annual changes and predictions of the membership of the inland fishery cooperatives in Japan. Aquaculture Science, 65 (1), 97-105. In Japanese with English Abstract. https://doi.org/10.11233/aquaculturesci.65.97

[15] Prakasha Kumar, A., Meriluoto, L., & Watt, R. (2026). How cold is too cold? A theoretical analysis of the optimal trigger for index insurance for frost damage to crops. American Journal of Agricultural Economics. Online published. https://doi.org/10.1002/ajae.70059

[16] Gyamerah, S. A., & Boiquaye, P. A. (2026). Optimizing Strike Temperatures for Basis Risk Reduction in Crop Yield Weather Index Insurance. North American Actuarial Journal. Published online. https://doi.org/10.1080/10920277.2026.2626903

[17] Ji, Y., Li, C., & Liao, Z. W. (2026). Weather derivative pricing under asymmetric temperature risk: A skew Ornstein–Uhlenbeck approach. International Review of Financial Analysis, 105327. https://doi.org/10.1016/j.irfa.2026.105327

[18] Liu, C., Shi, H., & Jia, Y. (2026). A $p$-tempered $\alpha$-stable Ornstein–Uhlenbeck model for temperature dynamics with applications to weather derivative pricing. Finance Research Letters, 110400. https://doi.org/10.1016/j.frl.2026.110400

[19] Yeboah, J. K. A., & Boiquaye, P. A. (2026). Stochastic temperature dynamics and growing degree day option pricing for maize climate risk management: a modified Ornstein–Uhlenbeck approach. Modeling Earth Systems and Environment, 12(5), 249. https://doi.org/10.1007/s40808-026-02886-6

[20] Tan, J. (2026). Pricing weather contracts under persistent memory in temperature. Journal of Risk and Insurance. Published Online. https://doi.org/10.1111/jori.70063

[21] Chen, Z., Lu, Y., Zhang, J., & Zhu, W. (2024). Managing weather risk with a neural network-based index insurance. Management Science, 70(7), 4306-4327. https://doi.org/10.1287/mnsc.2023.4902

[22] Zhang, J., Fan, K., Jin, Z., & Zhang, N. (2025). Optimal timing of green technology adoption for climate risk mitigation. Insurance: Mathematics and Economics, 103137. https://doi.org/10.1016/j.insmatheco.2025.103137

[23] Reguero, B. G., Beck, M. W., Schmid, D., Stadtmüller, D., Raepple, J., Schüssele, S., & Pfliegner, K. (2020). Financing coastal resilience by combining nature-based risk reduction with insurance. Ecological Economics, 169, 106487. https://doi.org/10.1016/j.ecolecon.2019.106487

[24] Chikhani, P., & Renne, J. P. (2025). An analytical framework to price long-dated climate-exposed assets. Quantitative Economics, 16(4), 1093-1146. https://doi.org/10.3982/QE2570

[25] Dudley, P. N., Battaile, B. C., & Lehman, B. (2026). A 16-Year Green Sturgeon Population Survey: Investigating River Discharge, Species Identification, Sampling Technology, Survey Extent and Possible Spawning Cyclic Dominance. Aquatic Conservation: Marine and Freshwater Ecosystems, 36(2), e70337. https://doi.org/10.1002/aqc.70337

[26] Erkinaro, J., Orell, P., Fossøy, F., Kytökorpi, M., Gjelland, K., Johansen, N., ... & Falkegård, M. (2026). Rapid increase in abundance and distribution of invasive pink salmon (*Oncorhynchus gorbuscha*) within a diverse, large Barents Sea catchment. Journal of Fish Biology, 108(6), 1875-1888. https://doi.org/10.1111/jfb.70348

[27] Darkwah, G. K., & Hossain, F. (2025). Exploring the potential of remote sensing-based river temperature tool for improving Columbia River reservoir management toward fish abundance outcomes. Water Resources Research, 61(9), e2024WR039639. https://doi.org/10.1029/2024WR039639

[28] Thalinger, B., Wolf, E., Traugott, M., & Wanzenböck, J. (2019). Monitoring spawning migrations of potamodromous fish species via eDNA. Scientific reports, 9(1), 15388. https://doi.org/10.1038/s41598-019-51398-0

[29] Chen, Z., Haucke, T., Beery, S., Bennett, K., Powell, A., Zuehsow, L., ... & Deegan, L. (2026). From snapshots to continuous estimates: Augmenting citizen science with computer vision for fish monitoring. Remote Sensing in Ecology and Conservation, 12(4), 562-576. https://doi.org/10.1002/rse2.70055

[30] Yoshioka, H. (2025). CIR bridge for modeling of fish migration on sub-hourly scale. Chaos, Solitons & Fractals, 199, 116874. https://doi.org/10.1016/j.chaos.2025.116874

[31] Yoshioka, H. (2026). Multiple timescales in collective motion: daily and intraday upstream fish migration focusing on Feller condition. Physica A, 697, 131695. https://doi.org/10.1016/j.physa.2026.131695

[32] Birghila, C., & Pflug, G. C. (2019). Optimal XL-insurance under Wasserstein-type ambiguity. Insurance: Mathematics and Economics, 88, 30-43. https://doi.org/10.1016/j.insmatheco.2019.05.005

[33] Boonen, T. J., & Jiang, W. (2025). Distributionally robust insurance under the Wasserstein distance. Insurance: Mathematics and Economics, 120, 61-78. https://doi.org/10.1016/j.insmatheco.2024.11.003

[34] Su, Y., & Wang, J. (2026). Optimal insurance allocation under Lambda value-at-risk. European Actuarial Journal. Published Online. https://doi.org/10.1007/s13385-026-00478-3

[35] Tang, Y., Chen, J., Li, D., & Wang, H. J. (2026). Recent Advances in Conditional Extreme Quantile Analysis. Annual Review of Statistics and Its Application, 13(1), 297-319. https://doi.org/10.1146/annurev-statistics-042324-014139

[36] Aktaş Aslan, T., & Bulut Karageyik, B. (2026). Insurance risk analysis using tempered stable subordinator. Journal of Applied Statistics, 53(2), 356-371. https://doi.org/10.1080/02664763.2025.2512967

[37] Wen, L., & Zhang, Y. (2025). The VaR-based probability equivalent level under the Esscher premium principle. Finance Research Letters, 108284. https://doi.org/10.1016/j.frl.2025.108284

[38] Chen, T., Wang, J., Wang, S., & Xia, C. (2025). Modeling the blockchain-related insurance contracts with moral hazard and adverse selection. Applied Mathematical Modelling, 116483. https://doi.org/10.1016/j.apm.2025.116483

[39] Liu, Z., & Yang, Y. (2020). Uncertain insurance risk process with multiple classes of claims. Applied Mathematical Modelling, 83, 660-673. https://doi.org/10.1016/j.apm.2020.03.022

[40] Rubshtein, BZ. A., Grabarnik, G. Y., Muratov, M. A., & Pashkova, Y.S. (2016). Foundations of Symmetric Spaces of Measurable Functions. Developments in Mathematics. Springer, Cham.

[41] Bellini, F., Laeven, R. J., & Rosazza Gianin, E. (2018). Robust return risk measures. Mathematics and Financial Economics, 12(1), 5-32. https://doi.org/10.1007/s11579-017-0188-x

[42] Bellini, F., & Rosazza Gianin, E. (2012). Haezendonck–Goovaerts risk measures and Orlicz quantiles. Insurance: Mathematics and Economics, 51(1), 107-114. https://doi.org/10.1016/j.insmatheco.2012.03.005

[43] Bellini, F., Laeven, R. J., & Rosazza Gianin, E. (2021). Dynamic robust Orlicz premia and Haezendonck–Goovaerts risk measures. European Journal of Operational Research, 291(2), 438-446. https://doi.org/10.1016/j.ejor.2019.08.049

[44] Strati, F. (2025). Risk measures on Musielak-Orlicz spaces: A state-dependent perspective for insurance. Insurance: Mathematics and Economics, 103174. https://doi.org/10.1016/j.insmatheco.2025.103174

[45] Laeven, R. J., Rosazza Gianin, E., & Zullino, M. (2026). Star-shaped and dynamic return risk measures via BSDEs. Finance and Stochastics, 30(3), 903-950. https://doi.org/10.1007/s00780-026-00598-4

[46] Yoshioka, H. (2026). A minimization principle behind the diffusion bridge of diurnal fish migration, Mathematical Biosciences, 396, 109684. https://doi.org/10.1016/j.mbs.2026.109684

[47] Gourieroux, C., & Jasiak, J. (2006). Autoregressive gamma processes. Journal of forecasting, 25(2), 129-152. https://doi.org/10.1002/for.978

[48] Monfort, A., Pegoraro, F., Renne, J. P., & Roussellet, G. (2017). Staying at zero with affine processes: An application to term structure modelling. Journal of Econometrics, 201(2), 348-366. https://doi.org/10.1016/j.jeconom.2017.08.013

[49] Iacopini, M., & Santagiustina, C. R. (2021). Filtering the intensity of public concern from social media count data with jumps. Journal of the Royal Statistical Society Series A: Statistics in Society, 184(4), 1283-1302. https://doi.org/10.1111/rssa.12704

[50] Brill, A. (2022). Variability signatures of a burst process in flaring gamma-ray blazars. The Astrophysical Journal, 936(2), 147. https://doi.org/10.3847/1538-4357/ac887a

[51] Anne, G., Lu, Y., Yu, X., Zhou, X. (2026). Near-unit-root theory for affine processes. Preprint. https://doi.org/10.48550/arXiv.2605.27859

[52] Brignone, R., & Gonzato, L. (2026). Econometric analysis of crude oil price dynamics using time series of option prices. Annals of Operations Research. Published Online. https://doi.org/10.1007/s10479-026-07057-5

[53] Pei, J., & Lu, Y. (2025). Forecasting natural disaster frequencies using nonstationary count time series models. Statistical Papers, 66(3), 72. https://doi.org/10.1007/s00362-025-01691-0

[54] Andersen, L. B., & Piterbarg, V. V. (2007). Moment explosions in stochastic volatility models. Finance and Stochastics, 11(1), 29-50. https://doi.org/10.1007/s00780-006-0011-7

[55] Keller-Ressel, M. (2011). Moment explosions and long-term behavior of affine stochastic volatility models. Mathematical Finance, 21(1), 73-98. https://doi.org/10.1111/j.1467-9965.2010.00423.x

[56] Bellini, F., & Rosazza Gianin, E. (2008). On Haezendonck risk measures. Journal of Banking & Finance, 32, 986-994. https://doi.org/10.1016/j.jbankfin.2007.07.007

[57] Rockafellar, R.T., & Uryasev, S. (2002). Conditional value-at-risk for general loss distributions. Journal of Banking & Finance, 26(7), 1443-1471. https://doi.org/10.1016/S0378-4266(02)00271-6

[58] Azuma, K. (2010). The Long-Term Fluctuation and Recent Characteristics in the Number of Ayu *Plecoglossus altivelis altivelis* Caught in the Shimanto River. Aquaculture Science, 58(3), 401-410. In Japanese with English abstract. https://doi.org/10.11233/aquaculturesci.58.401

[59] Sakai, A. (2010). Forecast of the first ascending day and number of ascending ayu *Plecoglossus altivelis altivelis* in rivers flowing into Lake Biwa. NIPPON SUISAN GAKKAISHI, 76(4), 670-677. In Japanese with English abstract. https://doi.org/10.2331/suisan.76.670

[60] Karatzas, I., & Shreve, S. (2014). Brownian motion and stochastic calculus. Springer, New York.

[61] Giné, X., Townsend, R., & Vickery, J. (2007). Statistical analysis of rainfall insurance payouts in southern India. American Journal of Agricultural Economics, 89(5), 1248–1254. https://doi.org/10.1111/j.1467-8276.2007.01092.x

[62] Okhrin, O., Odening, M., & Xu, W. (2013). Systemic weather risk and crop insurance: The case of China. Journal of Risk and Insurance, 80(2), 351-372. https://doi.org/10.1111/j.1539-6975.2012.01476.x

[63] Collier, B., Skees, J., & Barnett, B. (2009). Weather index insurance and climate change: Opportunities and challenges in lower income countries. The Geneva Papers on Risk and Insurance – Issues and Practice, 34(3), 401-424. https://doi.org/10.1057/gpp.2009.11

[64] Gao, N., Munari, C., & Xanthos, F. (2020). Stability properties of Haezendonck–Goovaerts premium principles. Insurance: Mathematics and Economics, 94, 94-99. https://doi.org/10.1016/j.insmatheco.2020.06.010

[65] Teschl, G. (2009). Mathematical Methods in Quantum Mechanics: With Applications to Schrödinger Operators. Graduate Studies in Mathematics, Vol. 99. American Mathematical Society, Providence, RI.

[66] Yoshioka, H. (2026). Diffusion bridge with misspecification: theory construction and application to high-resolution fish count data. Nonlinear Science. Published online. https://doi.org/10.1016/j.nls.2026.100264

[67] Foss, S., Korshunov, D., & Zachary, S. (2013). An introduction to heavy-tailed and subexponential distributions. Springer, New York.

[68] Ministry of Agriculture, Forestry and Fisheries (2026). Statistics of Agriculture, Forestry and Fisheries. Last accessed on November 23, 2026. https://www.maff.go.jp/j/tokei/kouhyou/kaimen_gyosei/pdf/gyogyou_seisan_25.pdf

[69] Tsukamoto, K., & Uchida, K., (1992), Migration mechanism of the ayu. In: Ilyichev VI, Anikiev VV (eds) Oceanic and anthropogenic controls of life in the Pacific Ocean, 145-172. Springer, Dordrecht. https://doi.org/10.1007/978-94-011-2773-8_12

[70] Anderson, S. C., Branch, T. A., Cooper, A. B., & Dulvy, N. K. (2017). Black-swan events in animal populations. Proceedings of the National Academy of Sciences, 114(12), 3252-3257. https://doi.org/10.1073/pnas.1611525114

[71] Oro, D., Doak, D. F., Giménez-Romero, À., & Genovart, M. (2026). Rare events and their role in ecological dynamics. Trends in Ecology & Evolution, 41(11). https://doi.org/10.1016/j.tree.2026.07.012

[72] Nakamura, T. (2018). Profitability of stocking to enhance populations of ayu and stream-dwelling salmonids for Japanese inland fishery cooperatives. NIPPON SUISAN GAKKAISHI, 84(4), 705-710. In Japanese with English Abstract. https://doi.org/10.2331/suisan.17-00069

[73] Teschl, G. (2012). Ordinary Differential Equations and Dynamical Systems. Graduate Studies in Mathematics, Vol. 140. American Mathematical Society, Providence, RI.

[74] Filipović, D. (2005). Time-inhomogeneous affine processes. Stochastic Processes and their Applications, 115(4), 639-659. https://doi.org/10.1016/j.spa.2004.11.006

[75] Kallsen, J., & Muhle-Karbe, J. (2010). Exponentially affine martingales, affine measure changes and exponential moments of affine processes. Stochastic Processes and their Applications, 120(2), 163-181. https://doi.org/10.1016/j.spa.2009.10.012

[76] Klenke, A. (2020). Probability theory. Springer, Cham.